\documentclass[11pt,a4paper]{article}

\usepackage{epsf}
\usepackage{cite}
\usepackage{graphicx}
\usepackage{subcaption} 

\usepackage{amsmath}
\usepackage{amssymb}
\usepackage{mathrsfs}
\usepackage{mathbbol}
\usepackage{multirow}
\usepackage{slashed}
\usepackage{amsfonts}
\usepackage{bbding}
\usepackage{array}
\usepackage[
colorlinks=true
,urlcolor=black
,anchorcolor=black
,citecolor=black
,filecolor=black
,linkcolor=black
,menucolor=black
,linktocpage=true
,pdfproducer=medialab
,pdfa=true
]{hyperref}

\usepackage{color} 
\usepackage[left=2cm,right=2cm,top=2cm,bottom=2cm]{geometry}
\usepackage{tikz}
\usetikzlibrary{shapes,arrows,positioning,automata,backgrounds,calc,er,patterns}
\usepackage[compat=1.1.0]{tikz-feynman}
\usepackage{contour}
\usepackage{placeins}
\usepackage{orcidlink}

\allowdisplaybreaks
\begin{document}
\begin{center}
\vspace*{1mm}
\vspace{1.3cm}
{\Large\bf
Can long-range interactions lead to observable \\
LNV $\pmb{\mu^- \to e^+}$ conversion rates?
}

\vspace*{1.2cm}
{\bf Chandan~Hati~\orcidlink{0000-0003-4033-0082} $^\text{a}$, Ana Martín-Galán~\orcidlink{0000-0001-6628-1851} $^\text{a}$ and Ana~M.~Teixeira~\orcidlink{0000-0002-4184-2728} $^\text{b}$ }

\vspace*{.5cm}
$^\text{a}$ {Instituto de F\'isica Corpuscular (IFIC), Universidad de Valencia-CSIC, E-46980 Valencia, Spain}

\vspace*{.2cm}
$^\text{b}$ Laboratoire de Physique de Clermont Auvergne (UMR 6533), CNRS/IN2P3,\\
Univ. Clermont Auvergne, 4 Av. Blaise Pascal, 63178 Aubi\`ere Cedex,
France
 
\end{center}

\vspace*{5mm}
\begin{abstract}
\noindent
In the context of minimal Standard Model extensions, 
the exchange of light Majorana neutrinos 
leads to neutrino-mass suppressed rates for lepton number violating (LNV) $\mu^-\to e^+$ conversion in nuclei. These rates are unobservable in any foreseeable experiment, which makes the process a potentially clean probe of LNV new physics. Concerning neutrinoless double beta ($0\nu\beta\beta$) decay, it is well known that neutral leptons with masses close to the nuclear momentum scale, or with interactions of non-standard chirality, can enhance the rate relative to light-neutrino exchange. We investigate whether a similar enhancement can render $\mu^-\to e^+$ conversion observable, both in the low-energy effective field theory extended with sterile neutrinos, as well as in well-motivated scenarios of new physics. We find that the interplay of constraints from $\pi^+\to\ell^+N$ decays, $\ell+E_T^{\mathrm{miss}}$ searches at the LHC and $0\nu\beta\beta$ decay forces the conversion rate to lie nine to sixteen orders of magnitude below the expected future sensitivity, depending on whether the $0\nu\beta\beta$ constraints apply. Short-range contributions are likewise known to be sensitive only to new physics well below the electroweak scale. Therefore, our findings suggest that any genuine future signal of LNV $\mu^-\to e^+$ conversion cannot come from new physics above the electroweak scale, but rather arise from non-trivial dynamics at sub-electroweak scales.
\end{abstract}

\section{Introduction}

Following the discovery of neutrino oscillations, many extensions of the Standard Model (SM) 
have been considered in order to accommodate massive neutrinos and sizeable flavour mixings in the lepton sector, in agreement with current data~\cite{deSalas:2020pgw,Esteban:2024eli,Beccaria:2026uzw}. Neutrinos are the only known elementary particles that can be described either as Dirac or Majorana fermions. In the latter case, this would open the door to extensive new phenomena, among which the possibility of transitions and decays violating total lepton number. Be it in direct relation with a mechanism for (Majorana) neutrino masses, or as an intrinsic feature of broader classes of New Physics (NP) models, lepton number violating (LNV) processes have been extensively investigated, and experimentally searched for.
In the framework of the SM effective field theory (SMEFT), the leading source of LNV is the dimension-five Weinberg operator~\cite{Weinberg:1979sa}. It arises, for instance, in the different realisations of the seesaw mechanism~\cite{Minkowski:1977sc,Yanagida:1979as,Gell-Mann:1979vob,Mohapatra:1979ia,Schechter:1980gr}. Lepton number violation can also stem from new interactions that are not directly related to neutrino masses~\cite{Babu:2001ex,deGouvea:2007qla,DeGouvea:2019wnq,Fridell:2023rtr,Esser:2026ehc}. Lepton number violating  processes have therefore been extensively investigated and searched for. Neutrinoless double beta ($0\nu\beta\beta$) decay is the most sensitive of these probes, 
and the strongest bounds arise from the limits on the half-life of xenon and germanium:  $T^{0\nu}_{1/2}>3.8\times10^{26}$~yr for ${}^{136}$Xe~\cite{KamLAND-Zen:2024eml} and $T^{0\nu}_{1/2}>1.9\times10^{26}$~yr for ${}^{76}$Ge~\cite{LEGEND:2025jwu}. For light-neutrino exchanges, the first limit translates into $m_{ee}<28$--$122$~meV for the effective Majorana mass, depending on the nuclear matrix elements (NMEs)~\cite{KamLAND-Zen:2024eml}. For a recent review of theoretical and phenomenological aspects of $0\nu\beta\beta$ decay see, for instance,~\cite{Coraggio:2026xoq}.

The $0\nu\beta\beta$ decay probes the $ee$ entry of a generalised effective Majorana mass matrix $m_{\alpha\beta}$. Searches for LNV have also focused on rare meson decays into two same-sign charged leptons, such as $M_1^\pm\to M_2^\mp\ell_\alpha^\pm\ell_\beta^\pm$, and on LNV tau decays~\cite{Atre:2005eb,Atre:2009rg,Abada:2017jjx,Abada:2019bac,Liao:2019gex,Liao:2020roy,Deppisch:2020oyx,Endo:2026qof,deVries:2026ujz,Graf:2026gfx}. As proposed in~\cite{Abada:2017jjx}, the associated bounds constrain the individual entries $m_{\alpha\beta}$. Even the best kaon limits (with branching ratios around of a few times $10^{-11}$~\cite{NA62:2019eax,NA62:2021zxl}) lead to bounds many orders of magnitude weaker than the one on $m_{ee}$~\cite{Abada:2017jjx}.

In the $e\mu$ sector, a particularly promising probe is LNV muon-to-positron conversion in nuclei~\cite{Kamal:1979vw,Vergados:1980cy,Vergados:1980fp,Leontaris:1982xz}
\begin{equation}\label{eq:mue-process}
\mu^- + (A,Z)\,\to\, e^+ + (A,Z-2)\,.
\end{equation}
This process is charged lepton flavour violating (cLFV),  and also violates total lepton number. It is thus complementary to $\mu^-\to e^-$ conversion and to $0\nu\beta\beta$ decays~\cite{Kuno:1999jp,Lee:2021hnx}. The final nucleus necessarily differs from the initial one, which precludes a coherent conversion. It can remain in its ground state or be in an excited state, such as the giant dipole resonance (GDR). For titanium targets, the final nucleus is calcium, and for aluminium targets it is sodium. The conversion rate is normalised to ordinary muon capture~\cite{Berryman:2016slh}
\begin{equation}\label{eq:R-def}
\mathrm{CR}(\mu^-\to e^+)\,\equiv\,R^{\mu^- e^+}\,=\,\frac{\Gamma\big(\mu^-+(A,Z)\to e^++(A,Z-2)\big)}{\Gamma\big(\mu^-+(A,Z)\to\nu_\mu+(A,Z-1)\big)}\,,
\end{equation}
and we denote it by $R^{\mu^- e^+}_{\mathrm{Ti}}$ for a titanium target. The best limits, at 90\% CL, were obtained by SINDRUM~II with titanium~\cite{SINDRUMII:1998mwd}
\begin{equation}\label{eq:expRmue}
R^{\mu^- e^+}_{\mathrm{Ti}}<1.7\times10^{-12}\quad\mbox{(ground state)}\,,\qquad
R^{\mu^- e^+}_{\mathrm{Ti}}<3.6\times10^{-11}\quad\mbox{(GDR)}\,.
\end{equation}
The experiments Mu2e~\cite{Mu2e:2014fns} and COMET~\cite{COMET:2018auw,Moritsu:2022lem} aim at sensitivities of order $10^{-17}$ for the cLFV and LNC $\mu^-\to e^-$ conversion in aluminium, with Mu2e-II aiming at further improvements~\cite{Mu2e-II:2022blh}. These experiments can also in principle search for $\mu^-\to e^+$ conversion, possibly with minor modifications of their setups. 
The future experimental sensitivity for the LNV  mode is less well established, as it depends on the target and on the background of positrons from radiative muon capture~\cite{Geib:2016atx,Yeo:2017fej,MacKenzie:2020hiu,Plestid:2020irv,Lee:2021hnx}. 
Throughout this work, we take $R_\ast=10^{-16}$ as a conservative benchmark for future sensitivity.

With only SM interactions, $\mu^-\to e^+$ conversion can proceed through the exchange of light Majorana neutrinos. Its amplitude is then proportional to the effective mass $m_{e\mu}=\sum_iU_{ei}U_{\mu i}m_i$, which also depends on the Majorana phases~\cite{Dery:2024lem}. The corresponding NMEs were computed for ${}^{48}$Ti in the quasiparticle random phase approximation (QRPA), together with those for heavy-neutrino exchange~\cite{Simkovic:2000ma,Domin:2004tk}. Additionally, shell-model calculations exist for ${}^{27}$Al~\cite{Divari:2002sq,Divari:2006lma}, recent works have revisited the nuclear responses for this mechanism, including pion-pole effects~\cite{Liao:2026ple}. Since the light-neutrino rate is suppressed by the tiny neutrino masses, current oscillation data and cosmological bounds imply that it lies more than twenty orders of magnitude below $R_\ast$. Any observation of $\mu^-\to e^+$ conversion would thus be a clean signal of new sources of LNV.

Heavy new physics can also induce the conversion through short-range operators of dimension nine. Such contributions to $\mu^-\to e^+$ conversion were studied in~\cite{Berryman:2016slh,Geib:2016daa}, in analogy with short-range contributions to $0\nu\beta\beta$ decays~\cite{Hirsch:1995ek,Pas:2000vn,Prezeau:2003xn,Bonnet:2012kh,Gonzalez:2015ady,Graf:2018ozy,Deppisch:2020ztt}. Recent work has allowed constructing improved nuclear operators for these interactions, including pion-pole effects, but no numerical estimates have been done so far~\cite{Liao:2026mcf}. With the estimate of~\cite{Berryman:2016slh},  a dimension-nine operator with $\mathcal{O}(1)$ couplings reaches $R_\ast$ only for NP scales between about 15 and 30~GeV. Short-range contributions to $R^{\mu^- e^+}_{\mathrm{Ti}}$ therefore require new physics well below the electroweak (EW) scale. In contrast, for $0\nu\beta\beta$ decays, the analogous operators are probed up to scales of a few TeV, which are also accessible to LNV searches at the LHC~\cite{Helo:2013dla}.

In what concerns $0\nu\beta\beta$ decays, long-range contributions can be strongly enhanced with respect to light-neutrino exchange. A neutral lepton with a mass close to the typical momentum exchanged between the nucleons, $|\mathbf q|\sim100$--$200$~MeV, avoids the suppression by the light-neutrino masses~\cite{Blennow:2010th,Mitra:2011qr,Lopez-Pavon:2012yda,Faessler:2014kka,Bolton:2019pcu}. Instead, interactions with non-standard chiralities select the momentum part of the neutrino propagator, which is not suppressed by any mass~\cite{Doi:1985dx,Hirsch:1996ye,Pas:1999fc,Deppisch:2012nb,Helo:2016vsi,Arbelaez:2016zlt}. As a result, $0\nu\beta\beta$ decay probes new LNV  interactions at scales far above the EW electroweak scale. In the SMEFT, LNV operators of dimension seven and nine have been classified~\cite{Babu:2001ex,Lehman:2014jma,Liao:2016hru,Graesser:2016bpz,Liao:2020jmn,Li:2020xlh}, and their effects on $0\nu\beta\beta$ decay and other observables, including loop-induced operator mixing, have been extensively analysed in~\cite{Cirigliano:2017djv,Cirigliano:2018yza,Fridell:2023rtr,Fridell:2024pmw,Graf:2025cfk,Liao:2025lxg,deVries:2026ujz,Esser:2026ehc,Graf:2026gfx,UrrutiaQuiroga:2026yee}. In addition, extensions with light sterile neutrinos were developed in~\cite{Dekens:2020ttz,deVries:2022nyh}. Chiral effective field theory ($\chi$EFT) then connects these operators to the nuclear level, including new short-range contributions~\cite{Cirigliano:2017tvr,Cirigliano:2018hja,Cirigliano:2020dmx,Scholer:2023bnn}. Light new states can also leave distinct imprints in $0\nu\beta\beta$ decay, such as Majoron emission~\cite{Cepedello:2018zvr} or then lead to displaced signals from long-lived particles~\cite{Bolton:2026gku}.

In this work, we investigate whether similar long-range enhancements can render $\mu^-\to e^+$ conversion observable (in particular for the above quoted sensitivity benchmark, $R_\ast$). 
We consider two contact interactions, one involving muons and one involving electrons. They are connected by the exchange of a neutral fermion with a mass in the MeV--GeV range, as shown in Figure~\ref{fig:contacts}, which we will subsequently discuss in greater detail. Lepton number is violated either by the Majorana mass of the neutral fermion or at one of the contact interactions. These two cases select the contributing component of the neutral lepton propagator, the mass part or the momentum part, respectively. 

We work in the low-energy effective field theory extended with sterile neutrinos ($\nu_R$-LEFT)~\cite{Jenkins:2017jig,Dekens:2020ttz}, and match it to the SMEFT extended with $\nu_R$ ($\nu$SMEFT)~\cite{delAguila:2008ir,Aparici:2009fh,Bhattacharya:2015vja,Liao:2016qyd} when necessary, for instance to apply collider constraints. This allows treating lepton number conserving (LNC) and LNV  contact interactions with arbitrary Lorentz structures and neutral fermion masses, in a single consistent framework.

Nuclear matrix elements for general interactions are not available for $\mu^-\to e^+$ conversion. We therefore estimate the rates following~\cite{Berryman:2016slh}, with a normalisation fixed by the light-neutrino calculation of~\cite{Domin:2004tk}. We assess the uncertainty of this estimate with several settings, which vary the NMEs and the effective momentum exchanged between the nucleons. The resulting spread reaches up to about four orders of magnitude in the rate. This corresponds to at most a factor of about three in the scales of new physics. It is thus small compared with the gaps of nine to sixteen orders of magnitude revealed by our findings, so our conclusions are robust, and hold against the large nuclear uncertainties.

While the conversion rate depends on the product of the two contact interactions, each can also be probed on its own by other processes. For sterile neutrinos lighter than the pion, $\pi^+\to\ell^+N$ decays constrain the contact interactions through the measured ratio $R_{e/\mu}$~\cite{PIENU:2015seu} and through searches for peaks in the positron spectrum~\cite{PIENU:2017wbj,Britton:1992xv,Bryman:2019bjg}. LHC searches for $\ell+E_T^{\mathrm{miss}}$~\cite{ATLAS:2017jbq}, recast for the $\nu$SMEFT operators in~\cite{Alcaide:2019pnf}, push the NP scales above the TeV, and are at the origin of the strongest bounds for heavier states. When the electron contact interaction is associated with a Majorana mass, the constraint from $0\nu\beta\beta$ decay~\cite{KamLAND-Zen:2024eml,LEGEND:2025jwu} pushes its scale much higher. Moreover, recall that the mixing of sterile states with the active neutrinos is bounded by global fits~\cite{Blennow:2023mqx} \footnote{Other low-energy observables, such as coherent neutrino-nucleus scattering, also probe sterile-neutrino interactions~\cite{Li:2020lba,Bolton:2021pey}.}. 

As we proceed to discuss, our findings suggest that these constraints keep the conversion rate nine to sixteen orders of magnitude below $R_\ast$, depending on whether the $0\nu\beta\beta$ constraints apply. We also explicitly demonstrate this in three models of new physics:
SM extensions via Majorana sterile neutrinos (including the type-I seesaw), addition of a Dirac pair protected by an $L_e-L_\mu$ symmetry, and finally a scenario with one LNC and one LNV contact interaction. Together with the short-range case, our results imply that a future signal of $\mu^-\to e^+$ conversion would point to new dynamics necessarily below the EW scale.

The manuscript is organised as follows: in Section~\ref{sec:EFT} we describe the $\nu_R$-LEFT framework, deriving the leading contributions to the LNV observables. In Section~\ref{sec:LHC-pion} we present and discuss relevant constraints from LHC searches and pion decays. Our first results are summarised in Section~\ref{sec:results:EFT}, in which we carry out a study of leading operator contributions to both $\mu^- \to e^-$ conversion in matter and neutrinoless double beta decays. We then consider some simple, illustrative NP models in Section~\ref{sec:results:benchmark:models}. Our final discussion and conclusions are presented in Section~\ref{sec:final-discussion}.

\section{Effective field theory frameworks}\label{sec:EFT}
If gauge-singlet sterile neutrinos $\nu_R$ have masses below the EW scale, they remain part of the low-energy particle
spectrum and therefore cannot be integrated out in a model-independent effective description of the relevant interactions. Above the EW scale, 
their interactions with
the SM fields are then described by $\nu$SMEFT~\cite{delAguila:2008ir,Aparici:2009fh,Bhattacharya:2015vja,Liao:2016qyd}; below the EW scale, the interactions will be described by the low-energy effective field theory 
$\nu_R$-LEFT. 

As clear from the subsequent discussion, the $\nu_R$-LEFT plays a central role in the present study, as two of the main processes of interest, $0\nu\beta\beta$ decay and LNV  $\mu^-\to e^+$ conversion, are nuclear-scale processes. 
Concerning the relevant high-energy collider processes, and when necessary, we will rather rely on the bottom-up matching to $\nu$SMEFT, to translate the considered experimental constraints into bounds on the corresponding $\nu_R$-LEFT operators.

Within the $\nu_R$-LEFT framework, lepton number can be violated through two distinctive mechanisms: the first is in association with a Majorana mass term for the neutrinos, as in the different realisations of the Seesaw mechanism~\cite{Minkowski:1977sc,Yanagida:1979as,Gell-Mann:1979vob,Mohapatra:1979ia,Schechter:1980gr}; another possibility stems from $\Delta L=2$ interactions between quarks, charged leptons and neutrinos, induced by new physics above the electroweak scale. 
In this section we first introduce the $\nu_R$-LEFT interactions relevant for mediating $0\nu\beta\beta$ decay and LNV $\mu^-\to e^+$ conversion. We then present the notation and describe our approach for estimating the rates for both processes with a general number of sterile neutrinos with arbitrary masses. Throughout, we will broadly follow the notation proposed in~\cite{Dekens:2020ttz} for $0\nu\beta\beta$ decays.

\subsection{The $\nu_R$-LEFT framework}\label{sec:nuREFT}
We begin by extending the SM particle content via the addition of $n_s$ singlets $\nu_R$. 
One can construct a multiplet of neutral leptons in generation space as $N=(\nu_L,\nu_R^c)^T$ (with $\nu_L$ denoting the three active neutrinos). The mass terms can be generically cast as 
\begin{equation}\label{eq:nl-mass}
\mathcal L_\text{mass}\,=-\frac12\,\overline{N^c}\,M_\nu\,N+\mathrm{h.c.},\qquad
M_\nu=\begin{pmatrix}M_L & M_D^*\\ M_D^\dagger & M_R^\dagger\end{pmatrix},
\end{equation}
in which $M_D$ is a Dirac mass matrix and $M_R$ the Majorana mass matrix of the singlets. Likewise, $M_L$ denotes the Majorana mass matrix of the 
active neutrinos, induced by the Weinberg operator or by other higher-dimensional LNV SMEFT operator ($d\geq 7$). 
The complex
symmetric matrix $M_\nu$ can be diagonalised by a unitary $(3+n_s)\times(3+n_s)$ matrix $U$
\begin{equation}\label{eq:nl-takagi}
U^T\,M_\nu \,U\,=\,\mathrm{diag}(m_1,\dots,m_{3+n_s}),\qquad m_i\geq0,\qquad \text{and with }\, N\,=\,U\, P_L \,\nu\,,
\end{equation}
with $\nu_i=\nu_i^c$ the (Majorana) mass eigenstates. 
In the above, $P=(\mathbf{1}_3,0)$ and $P_s=(0,\mathbf{1}_{n_s})$ denote 
the projections on the active and sterile components, respectively:
\begin{equation}\label{eq:nl-fields}
\nu_L\,=\,P\,U\,P_L\,\nu\,,\qquad 
\nu_L^c\,=\,P\,U^*\,P_R\,\nu\,,\qquad 
\nu_R\,=\,P_s\,U^*\,P_R\,\nu\,,\qquad 
\nu_R^c\,=\,P_s\,U\,P_L\,\nu \,.
\end{equation}
Under the assumption of a type-I seesaw mechanism, $M_L=0$, implying
\begin{equation}\label{eq:nl-typeI}
\sum_{i=1}^{3+n_s}U_{\alpha i}\,U_{\beta i}\,m_i\,=\,0\qquad(\alpha,\beta=e,\mu,\tau),
\end{equation}
with the sum running over all mass eigenstates.

\bigskip
Below the EW scale, charged current interactions connecting the lepton and the quark sector can be effectively 
described by four-fermion operators. Following the notation of~\cite{Dekens:2020ttz}, the most general set of dimension six charged-current operators, both lepton number conserving and violating (i.e. $\Delta L=0,2$) involves bilinears of the form
$(\bar u\,\Gamma\, d)(\bar e\, \Gamma^\prime \, \nu)$, 
with $\Gamma,\Gamma^\prime$ denoting different Lorentz structures, and involving both $\nu_L$ and $\nu_R$. 
One has
\begin{align}\label{eq:nl-LCC}
\mathcal{L}_{\mathrm{CC}}\,=\,
\frac{2G_F}{\sqrt2}\Big\{
&\bar u_L\gamma^\mu d_L\,\big[\bar e_L\gamma_\mu c_{VL}\,\nu_L+\bar e_R\gamma_\mu C_{VL}\,\nu_L^c
+\bar e_R\gamma_\mu \bar c_{VL}\,\nu_R+\bar e_L\gamma_\mu \bar C_{VL}\,\nu_R^c\big]\nonumber \\
+&\bar u_R\gamma^\mu d_R\,\big[\bar e_L\gamma_\mu c_{VR}\,\nu_L+\bar e_R\gamma_\mu C_{VR}\,\nu_L^c+\bar e_R\gamma_\mu \bar c_{VR}\,\nu_R+\bar e_L\gamma_\mu \bar C_{VR}\,\nu_R^c\big]\nonumber\\
+\,&\bar u_R d_L\,\big[\bar e_R\, c_{SL}\,\nu_L+\bar e_L\, C_{SL}\,\nu_L^c+\bar e_L\, \bar c_{SL}\,\nu_R
+\bar e_R\, \bar C_{SL}\,\nu_R^c\big]\nonumber\\
+\,&\bar u_L d_R\,\big[\bar e_R\, c_{SR}\,\nu_L+\bar e_L\, C_{SR}\,\nu_L^c+\bar e_L\, \bar c_{SR}\,\nu_R
+\bar e_R\, \bar C_{SR}\,\nu_R^c\big]\nonumber\\
+\,&\bar u_R\sigma^{\mu\nu}d_L\;\bar e_R\sigma_{\mu\nu}\big[c_T\,\nu_L+\bar C_T\,\nu_R^c\big]+ \bar u_L\sigma^{\mu\nu}d_R\;\bar e_L\sigma_{\mu\nu}\big[C_T\,\nu_L^c+\bar c_T\,\nu_R\big]\Big\}+\mathrm{h.c.}\,.
\end{align}
Here $\bar e=(\bar e,\bar\mu,\bar\tau)$ is a (row) vector in flavour space, $c_X$ and $C_X$ are $3\times3$ matrices, and 
$\bar c_X$ and $\bar C_X$ are $3\times n_s$ matrices. Finally, $X\in\{VL,VR,SL,SR,T\}$ labels the quark bilinear. Assigning
lepton number $L=1$ to $\nu_R$, the interactions proportional to $c_X$ and $\bar c_X$ conserve lepton number, while $C_X$ and $\bar C_X$
violate it by two units. 
The different coefficients are all dimensionless, and the contact interactions $(\mathcal{C}_i/\Lambda^2)\,\mathcal{O}$ can be recast as $ \mathcal{C}^\prime_i\,\mathcal{O}$,
with  $\mathcal{C}^\prime=\mathcal{C}\,v^2/\Lambda^2$, and $v=(\sqrt2G_F)^{-1/2}\simeq246\,\mathrm{GeV}$\footnote{The SM charged current corresponds to $c_{VL}=-2V_{ud}\,\mathbf{1}$, that is, to the dimensionful coupling
$|G_{\mathrm{SM}}|=2\sqrt2\,G_F\, V_{ud}$.}. 

\begin{figure}[t!]
\centering
\includegraphics[width=0.8\textwidth]{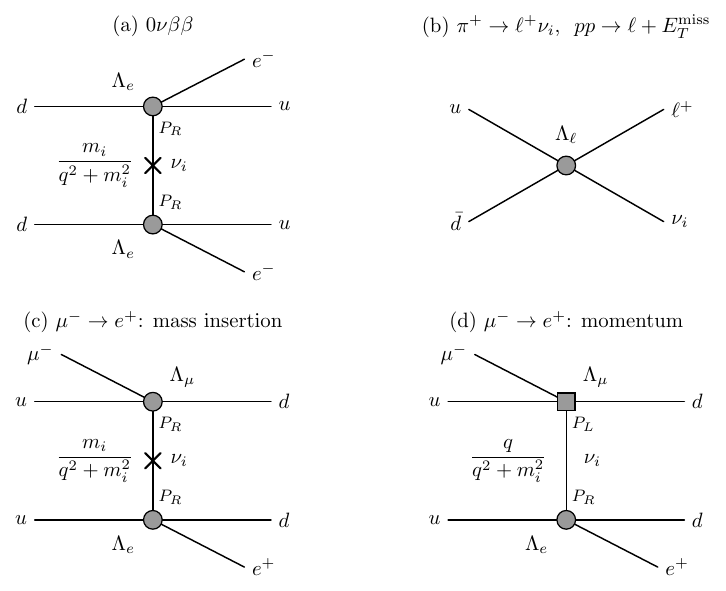}
\caption{Contact interactions of Eq.~(\ref{eq:nl-LCC}) connected by the exchange of a neutral lepton $\nu_i$ of mass $m_i$, leading to different processes relevant for this work; $q$ denotes the momentum exchanged between the two nucleons.  Full circles denote lepton-number-conserving contact interactions ($c_X$, $\bar{c}_X$), and squares lepton-number-violating ones ($C_X$, $\bar{C}_X$). The cross along the neutral lepton propagator denotes a Majorana mass insertion. Each contact interaction is associated with its scale, denoted $\Lambda_e$ or $\Lambda_\mu$, depending on whether it involves an electron or a muon.}
\label{fig:contacts}
\end{figure}

The diagrams in Figure~\ref{fig:contacts} illustrate how the contact interactions enter the processes considered in this work. Firstly, let us consider $0\nu\beta\beta$ decays, corresponding to panel~(a). In this case, two contact interactions involving an electron are connected by the exchange of a neutral lepton $\nu_i$ and the relevant decay rate scales as $\Lambda_e^{-8}$ (with $\Lambda_e$ the scale associated with the effective interaction). The LNV $\mu^-\to e^+$ conversion proceeds in a similar way, as illustrated in panels~(c) and (d). In this case, $\nu_i$ connects a contact interaction involving the muon (captured on a nucleon) to a contact interaction involving the electron (emitted positron), and the conversion rate scales as $(\Lambda_e\Lambda_\mu)^{-4}$.
The violation of lepton number by two units can arise in two different ways. In panel~(c), both contact interactions conserve lepton number and couple to the same chirality of $\nu_i$; lepton number is thus violated by the Majorana mass of $\nu_i$ in its propagator. A second possibility is displayed in panel~(d), in which lepton number is directly violated by the muon contact interaction. Notice that $q\sim 100$~MeV is the typical momentum exchanged between the two nucleons. For light neutrinos, $m_i\ll q$, the mass term is suppressed by $m_i/q\sim 10^{-9}$, which explains 
the tiny light-neutrino rates. Finally, each contact interaction alone allows for the production of $\nu_i$ in $\pi^+\to\ell^+\nu_i$ decays and in $pp\to\ell+E_T^{\mathrm{miss}}$ at the LHC; these four-fermion exchanges are depicted in panel~(b), and the associated rates scale as $\Lambda_\ell^{-4}$ ($\ell=e,\mu$).

The amplitudes for the processes here considered involve the propagation of neutrino mass eigenstates between two (effective) charged-current vertices. It is therefore convenient to express the contact interactions of Eq.~(\ref{eq:nl-LCC}) in the physical neutrino basis, where the neutrino propagator is diagonal, so that contributions from the different mass eigenstates can be treated separately. The resulting couplings now incorporate the active-sterile neutrino mixing encoded in the generalised mixing matrix $U$ (cf. Eqs.~(\ref{eq:nl-takagi}, \ref{eq:nl-fields})), and one can thus describe the contributions of an arbitrary number of (heavier) sterile neutrinos with generic masses.
In the mass basis, the effective Lagrangian of Eq.~\eqref{eq:nl-LCC} can be expressed as
\begin{align}\label{eq:nl-LCCmass}
\mathcal{L}_{\mathrm{CC}}^{m}\,=\,\frac{2G_F}{\sqrt2}\Big\{
&\bar u\gamma^\mu P_Ld\;\bar e\gamma_\mu\big(C_{\textrm{VLL}}P_L+C_{\textrm{VLR}}P_R\big)\nu
+\bar u\gamma^\mu P_Rd\;\bar e\gamma_\mu\big(C_{\textrm{VRL}}P_L+C_{\textrm{VRR}}P_R\big)\nu\nonumber\\
+\,&\bar uP_Ld\;\bar e\big(C_{\textrm{SLL}}P_L+C_{\textrm{SLR}}P_R\big)\nu
+\bar uP_Rd\;\bar e\big(C_{\textrm{SRL}}P_L+C_{\textrm{SRR}}P_R\big)\nu\nonumber\\
+\,&\bar u\sigma^{\mu\nu}P_Ld\;\bar e\sigma_{\mu\nu}C_{\textrm{TLL}}P_L\nu
+\bar u\sigma^{\mu\nu}P_Rd\;\bar e\sigma_{\mu\nu}C_{\textrm{TRR}}P_R\nu\Big\}+\mathrm{h.c.}\,,
\end{align}
in which $\nu=(\nu_1,\dots,\nu_{3+n_s})^T$. From Eq.~\eqref{eq:nl-fields}, the $3\times(3+n_s)$ coupling matrices can be recast as 
\begin{equation}\label{eq:nl-Cmass}
\begin{aligned}
C_{\textrm{VLL}}&=c_{VL}PU+\bar C_{VL}P_sU, \quad \quad & C_{\textrm{VLR}}&=C_{VL}PU^*+\bar c_{VL}P_sU^*,\\
C_{\textrm{VRL}}&=c_{VR}PU+\bar C_{VR}P_sU, & C_{\textrm{VRR}}&=C_{VR}PU^*+\bar c_{VR}P_sU^*,\\
C_{\textrm{SLL}}&=c_{SL}PU+\bar C_{SL}P_sU, & C_{\textrm{SLR}}&=C_{SL}PU^*+\bar c_{SL}P_sU^*,\\
C_{\textrm{SRL}}&=c_{SR}PU+\bar C_{SR}P_sU, & C_{\textrm{SRR}}&=C_{SR}PU^*+\bar c_{SR}P_sU^*,\\
C_{\textrm{TLL}}&=c_{T}PU+\bar C_{T}P_sU, & C_{\textrm{TRR}}&=C_{T}PU^*+\bar c_{T}P_sU^*.
\end{aligned}
\end{equation}
We highlight that the above mass-basis formulation 
offers a common starting point for the computation 
of the observables under scrutiny, i.e. $0\nu\beta\beta$ decay and $\mu^-\to e^+$ conversion. Moreover, 
the chirality structure of the vertices determines which component of the propagator contributes: the mass- or momentum-dependent part. This distinction will be central to our discussion of long-range contributions to $\mu^-\to e^+$ conversion.

\subsection{Neutrinoless double beta decay}

The $0\nu\beta\beta$ decay rate receives contributions from different combinations of charged-current interactions. In particular, the chirality of the electrons determines the relevant amplitudes, while the exchange of the different neutrino mass eigenstates introduces a non-trivial dependence on their masses and mixing parameters. Following \cite{Cirigliano:2018yza,Dekens:2020ttz}, the $0\nu\beta\beta$ half-life $T_{1/2}^{0\nu}$ can be expressed as
\begin{equation}\label{eq:bb-T}
\big(T_{1/2}^{0\nu}\big)^{-1}=g_A^4\Big\{G_{01}\big(|A_L|^2+|A_R|^2\big)-2\,(G_{01}-G_{04})\,\mathrm{Re}\big(A_L^*A_R\big)+G_{09}\,|A_M|^2+G_{06}\,\mathrm{Re}\big[(A_L-A_R)A_M^*\big]\Big\},
\end{equation}
in which $G_{0k}$ are phase-space factors. In the above, $A_L$ ($A_R$) corresponds to the contributions associated with two left-handed (right-handed) electrons, and $A_M$ corresponds to those with one electron of each chirality, with
each amplitude being a sum over the neutrino mass eigenstates. Each term is a product of the couplings of Eq.~(\ref{eq:nl-Cmass}) at the two vertices, weighted by a combination of NMEs. The terms proportional to $m_i$ arise from the mass (scalar) part of the neutrino propagator, and involve couplings to the same chirality of $\nu_i$ at both vertices. The terms proportional to the nucleon mass $m_N$ or to $B$ arise from the momentum part of the propagator, involving opposite chiralities, and are not suppressed by $m_i$. Omitting the mass eigenstate index of the couplings, the amplitudes $A_L$ and $A_M$ are then given by~\cite{Cirigliano:2018yza,Dekens:2020ttz} %
\begin{align}
A_L={}&-\frac{1}{4m_e}\sum_i\Big\{m_i\Big[\mathcal M_V\,(C_{\textrm{VLL}}+C_{\textrm{VRL}})^2
+\mathcal M_A\,(C_{\textrm{VLL}}-C_{\textrm{VRL}})^2+\mathcal M_S\,(C_{\textrm{SRR}}+C_{\textrm{SLR}})^2
\nonumber\\
&\qquad+\frac{B^2}{m_\pi^2}\,\mathcal M_{PS}\,(C_{\textrm{SRR}}-C_{\textrm{SLR}})^2-\mathcal M_{TT}\,C_{\textrm{TRR}}^2
+\frac{2m_\pi^2}{g_A^2}\,g_\nu^{NN}(m_i)\,M_{F,sd}\,\big(C_{\textrm{VLL}}^2+C_{\textrm{VRL}}^2\big)\Big]\nonumber\\
&\quad-2B\,\mathcal M_{PS}\,(C_{\textrm{VLL}}-C_{\textrm{VRL}})(C_{\textrm{SRR}}-C_{\textrm{SLR}})+m_N\,\mathcal M_{TV}\,(C_{\textrm{VLL}}+C_{\textrm{VRL}})\,C_{\textrm{TRR}}\Big\},\label{eq:bb-AL}\\[6pt]
A_M={}&\frac{1}{2m_e}\sum_i\Big[-m_N\,\mathcal M_{VA}\,C_{\textrm{VLL}}C_{\textrm{VLR}}
+m_i\,\mathcal M_{TA}\,(C_{\textrm{VLL}}-C_{\textrm{VRL}})\,C_{\textrm{TLL}}\nonumber\\
&\qquad+\frac{m_i}{2}\,\mathcal M_{VS}\,(C_{\textrm{VLL}}+C_{\textrm{VRL}})(C_{\textrm{SLL}}+C_{\textrm{SRL}})+B\,\mathcal M_{TP}\,(C_{\textrm{SLL}}-C_{\textrm{SRL}})\,C_{\textrm{TRR}}\Big]-\big(L\leftrightarrow R\big),\label{eq:bb-AM}
\end{align}
and $A_R$ can be obtained from $A_L$ via the exchange  $L\leftrightarrow R$. Here $m_N$ is the nucleon mass and $B=m_\pi^2/(m_u+m_d)$. The NMEs enter through the following combinations
\begin{align}\label{eq:bb-combos}
\mathcal M_V&=-\frac{g_V^2}{g_A^2}M_F+M_{GT}^{MM}+M_T^{MM},\nonumber \\
\mathcal M_A&=M_{GT}^{AA}+M_{GT}^{AP}+M_{GT}^{PP}+M_T^{AP}+M_T^{PP},\nonumber \\
\mathcal M_{PS}&=\frac{1}{2}M_{GT}^{AP}+M_{GT}^{PP}+\frac{1}{2}M_T^{AP}+M_T^{PP},\nonumber \\
\mathcal M_S&=\frac{g_S^2}{g_A^2}M_F,\qquad \mathcal M_{VS}=\frac{g_Vg_S}{g_A^2}M_F,\qquad
\mathcal M_{TT}=16\,\frac{g_T^2}{g_A^2}\,M_{GT}^{AA},\nonumber \\
\mathcal M_{VA}&=2\,\frac{g_A}{g_M}\big(M_{GT}^{MM}+M_T^{MM}\big),\qquad
\mathcal M_{TP}=\frac{g_T}{g_A}\big(M_{GT}^{AP}+M_T^{AP}\big),\nonumber \\
\mathcal M_{TA}&=\frac{g_T}{g_A}\big(2M_{GT}^{AA}+M_{GT}^{AP}+M_T^{AP}\big),\nonumber \\
\mathcal M_{TV}&=-4\,\frac{g_T'g_V}{g_A^2}\,\frac{m_\pi^2}{m_N^2}\,M_{F,sd}+16\,\frac{g_T}{g_M}\big(M_{GT}^{MM}+M_T^{MM}\big),
\end{align}
which follow from the leading-order nucleon matrix elements of the quark bilinears in Eq.~(\ref{eq:nl-LCCmass})~\cite{Cirigliano:2017djv,Cirigliano:2018yza,Dekens:2020ttz,deVries:2022nyh}. The nucleon couplings are listed in Table~\ref{tab:bb-inputs}, where $g_M$ is the isovector magnetic moment. The combinations are built from the Fermi ($F$), Gamow--Teller ($GT$) and tensor ($T$) NMEs of light-neutrino exchange. Their superscripts indicate which parts of the currents of the two nucleons are combined. These are the axial ($A$), induced pseudoscalar ($P$) and magnetic ($M$) parts~\cite{Cirigliano:2018yza}. For instance, $M_{GT}^{AP}$ combines the axial current of one nucleon with the induced pseudoscalar current of the other. Finally, $M_{F,sd}$ is the short-distance Fermi NME. It enters through the contact term $g_\nu^{NN}$ discussed below.

The NMEs depend on the mass $m$ of the exchanged neutrino. While this dependence is negligible for the light neutrinos, it is important for sterile states with masses larger than the typical scale of momentum exchanged between the two nucleons, $|\mathbf q|\sim100$--$200\,\mathrm{MeV}$~\cite{Engel:2016xgb,Faessler:2014kka}. Since for these NMEs only the light- and heavy-neutrino limits are available, we rely on the interpolation between the two limits given by~\cite{Faessler:2014kka,deVries:2022nyh}
\begin{equation}\label{eq:bb-interp}
M_n(m)=M_n(0)\,\frac{m_{a,n}^2}{m_{a,n}^2+m^2}\,,\qquad m_{a,n}^2=m_\pi^2\,\frac{M_{n,sd}}{M_n(0)}\,,
\end{equation}
where $n$ labels the NME components of Eq.~(\ref{eq:bb-combos}). Here $M_n(0)$ is the NME for a massless neutrino, which applies to the light neutrinos. The short-distance NME ($M_{n,sd}$) is the matrix element of the contact interaction to which the exchange of a heavy neutrino reduces. The crossover mass $m_{a,n}$ separates the two regimes. The neutrino mass sets the range $1/m$ of the potential between the two nucleons. For $m\ll m_{a,n}$, this range exceeds the typical internucleon distance and $M_n(m)\simeq M_n(0)$. For $m\gg m_{a,n}$, the range is much shorter and the exchange acts as a contact interaction. The NME then falls as $M_n(m)\simeq m_\pi^2M_{n,sd}/m^2$, and requiring Eq.~(\ref{eq:bb-interp}) to reproduce this limit fixes $m_{a,n}$. It turns out to be of the order of the typical momentum transfer, and  plays the role of the effective momentum in the interpolating formula of~\cite{Faessler:2014kka}. The momentum $q_D$ of Eq.~(\ref{eq:mue-qD}) plays the same role for $\mu^-\to e^+$ conversion. Since the mass dependence of the magnetic components, $M_{GT}^{MM}$ and $M_T^{MM}$, is not available, we assign them the crossover mass of $M_{GT}^{AA}$.

The contact term $g_\nu^{NN}$ in Eq.~(\ref{eq:bb-AL}) encodes the contribution of hard neutrinos. These carry momenta of the order of the chiral-symmetry-breaking scale and are not captured by the long-range NMEs. In $\chi$EFT, their effect appears as a two-nucleon contact interaction~\cite{Cirigliano:2018hja,Cirigliano:2020dmx}. For light neutrinos, the contact term takes the value $g_\nu^{NN}(0)$ given in Table~\ref{tab:bb-inputs}. For a heavy neutrino, it must reproduce the contact interaction induced at short distances, $g_\nu^{NN}(m)\to-2\,\hat g_1^{NN}(m)/m^2$. Here $\hat g_1^{NN}(m)$ is the low-energy constant of this interaction. We take its dependence on $m$ from~\cite{deVries:2022nyh}, with $\hat g_1^{NN}(m_0)=1$ at $m_0=2\,\mathrm{GeV}$. We interpolate between the two limits as
\begin{equation}\label{eq:bb-gnn}
g_\nu^{NN}(m)=\frac{g_\nu^{NN}(0)}{1-m^2g_\nu^{NN}(0)/\big[2\,\hat g_1^{NN}(m)\big]}\,.
\end{equation}

Table~\ref{tab:bb-inputs} summarises the hadronic and nuclear inputs used throughout this work. We use the NMEs computed in the quasiparticle
random-phase approximation~\cite{Hyvarinen:2015bda} and in the nuclear shell model~\cite{Menendez:2017fdf}, as
quoted in~\cite{Scholer:2023bnn}.
\renewcommand{\arraystretch}{1.3}
\begin{table}[t]
\centering\small
\begin{tabular}{l l l}
\hline
Quantity & Value & \\
\hline
$g_V$, $g_A$, $g_S$, $g_T$ & $1$, $1.271$, $0.97$, $0.99$ & \cite{Cirigliano:2018yza}\\
$g_M$, $g_T'$, $B=m_\pi^2/(m_u+m_d)$ \hspace*{6mm}
& $4.7$, $1$, $2.7\,\mathrm{GeV}$ & \cite{Cirigliano:2018yza}\\
$g_\nu^{NN}(0)$; $\hat g_1^{NN}(m_0)$, $m_0$ & $-(3.6\pm1.8)\,\mathrm{fm}^2$; $1$, $2\,\mathrm{GeV}$ & \cite{deVries:2022nyh}\\
$G_{01}$, $G_{04}$, $G_{06}$, $G_{09}$ (${}^{76}\mathrm{Ge}$) & $0.22$, $0.19$, $0.33$, $0.48$ $\times10^{-14}\,\mathrm{yr}^{-1}$ & \cite{Cirigliano:2018yza}\\
$G_{01}$, $G_{04}$, $G_{06}$, $G_{09}$ (${}^{136}\mathrm{Xe}$) & $1.5$, $1.2$, $1.8$, $2.8$ $\times10^{-14}\,\mathrm{yr}^{-1}$ & \cite{Cirigliano:2018yza}\\
NMEs & QRPA (${}^{76}\mathrm{Ge}$, ${}^{136}\mathrm{Xe}$); & \\ 
& 
shell model (${}^{48}\mathrm{Ca}$, ${}^{76}\mathrm{Ge}$, ${}^{136}\mathrm{Xe}$) \hspace*{6mm}& \cite{Hyvarinen:2015bda,Menendez:2017fdf,Scholer:2023bnn}\\
$T_{1/2}^{0\nu}$ (90\% CL) & $>3.8\times10^{26}$\,yr (${}^{136}\mathrm{Xe}$), & \cite{KamLAND-Zen:2024eml}\\
& $>1.9\times10^{26}$\,yr (${}^{76}\mathrm{Ge}$) & \cite{LEGEND:2025jwu}\\
\hline
\end{tabular}
\caption{Inputs used for the estimation of $0\nu\beta\beta$ rates: couplings, contact term parameters, phase-space factors and NMEs. We also list relevant
experimental limits on the half-life.}
\label{tab:bb-inputs}
\end{table}
\renewcommand{\arraystretch}{1.}

\subsection{LNV $\mu^- \to e^+$ conversion}
For titanium targets, and following~\cite{Berryman:2016slh}, we normalise
the rate for LNV $\mu^- \to e^+$ conversion to ordinary muon capture 
\begin{equation}\label{eq:mue-R}
R^{\mu^- e^+}_\text{Ti}\,=\,\frac{\Gamma(\mu^-\,\mathrm{Ti}\to e^+\,\mathrm{Ca})}{\Gamma(\mu^-\,\mathrm{Ti}\to\nu_\mu\,\mathrm{Sc})}\,.
\end{equation}
As mentioned in the Introduction, the current best limit for the transition into a ${}^{48}\mathrm{Ca}$ nuclei in the ground state is $R^{\mu^- e^+}_\text{Ti}<1.7\times10^{-12}$ (90\% CL)~\cite{SINDRUMII:1998mwd}. We also recall that throughout this work, we conservatively elect $R_\ast=10^{-16}$ as a benchmark sensitivity for future experiments (see, e.g.~\cite{Yeo:2017fej}). 

At present, there exist nuclear structure computations for the promising ${}^{48}\mathrm{Ti}$ target nucleus~\cite{Domin:2004tk}; the contributions of short-range $\Delta L=2$ operators have been estimated in~\cite{Geib:2016atx}. 
Concerning 
the rates of light ($\nu$) and heavy neutrino ($N$) exchange for 
${}^{48}\mathrm{Ti}$, these have been obtained in the framework of renormalised proton-neutron quasiparticle random phase approximation~\cite{Domin:2004tk}
\begin{equation}\label{eq:mue-domin}
R^{\mu^- e^+}_\text{Ti}|_\text{light}\, =\, 
\kappa\,|M_\nu|^2\,\Big|\frac{m_{e\mu}}{m_e}\Big|^2\quad\mathrm{and}\quad 
R^{\mu^- e^+}_\text{Ti}|_\text{heavy}\,=\, 
\kappa\,|M_N|^2\,\big|m_p\langle M_N^{-1}\rangle_{e\mu}\big|^2,
\end{equation}
where $\kappa=2.6\times10^{-22}$, 
and $m_{e,p}$ respectively denote the electron and the proton mass. 
One has further introduced the following quantities: 
\begin{equation}
    m_{e\mu}=\sum_iU_{ei}U_{\mu i}m_i\quad\mathrm{and}\quad\langle
M_N^{-1}\rangle_{e\mu}=\sum_NU_{eN}U_{\mu N}/M_N.
\end{equation} 
Note that here the weak vertex has been directly normalised to $G_F$ (without $V_{ud}$). 

For the light-neutrino contribution, the NME is $|M_\nu|=0.025$ with short-range correlations and $0.125$ without; for the heavy-neutrino NME one has
$|M_N|=5.19$ and $22.8$, respectively. Unfortunately, hadronic currents and NMEs for the general interactions of
Eq.~\eqref{eq:nl-LCC} are not available, so in our study we will therefore use a na\"ive dimensional estimate, closely following the approach of~\cite{Berryman:2016slh} (which is formulated for the physical couplings of Eq.~\eqref{eq:nl-Cmass}). 

For a $\Delta L=2$ operator of dimension nine, $g\,O/\Lambda^5$, the conversion ratio can be estimated as~\cite{Berryman:2016slh}
\begin{equation}\label{eq:mue-berryman}
R^{\mu^- e^+}_\text{Ti} \, \simeq\, |g|^2\,\Big(\frac{\sqrt2}{G_F}\Big)^2\,\frac{Q^6}{\Lambda^{10}}\,,
\end{equation}
for which the scale $Q$ absorbs the hadronic and nuclear matrix elements as well as the phase space dependency. When a neutrino of mass $m$
is exchanged between an electron and a muon vertex, the coefficient $|g|/\Lambda^5$ of the effective
dimension-nine operator corresponds to the product of the vertex couplings and of the neutrino
propagator, $G_eG_\mu K(m)$. 
In the mass basis we can therefore write
\begin{equation}\label{eq:mue-nda}
R^{\mu^- e^+}_\text{Ti} \,=\, \Big(\frac{\sqrt2}{G_F}\Big)^2Q^6\sum_{X,Y}|\varepsilon_{XY}|^2,\qquad
\varepsilon_{XY}=(\sqrt2\,G_F)^2\sum_iC_{X,ei}\,C_{Y,\mu i}\,K_{XY}(m_i),
\end{equation}
where $X$ and $Y$ run over the ten Lorentz structures of Eq.~\eqref{eq:nl-LCCmass}, respectively for the electron and muon vertices.

As it occurs for $0\nu\beta\beta$ decays, the exchanged neutrino propagates between two nucleons and carries a three-momentum of the order of the
inverse internucleon distance, $|\mathbf q|\sim100$--$200\,\mathrm{MeV}$~\cite{Engel:2016xgb,Faessler:2014kka}. We use the static approximation
of the potential region~\cite{Cirigliano:2017tvr,Dekens:2020ttz} (in which the energy of the neutrino is neglected
against $|\mathbf q|$), and keep the part of the propagator selected by the two projectors at the two contact vertices for a typical
momentum $q$
\begin{equation}\label{eq:mue-kernels}
K_{XY}(m)=\begin{cases}K_{\mathrm{m}}(m)=\dfrac{m}{q^2+m^2}\,, & X=Y\,,\\[8pt]
K_{\mathrm{p}}(m)=\dfrac{q}{q^2+m^2}\,, & X \neq Y\,.\end{cases}
\end{equation}
with $K_{\mathrm{m}(p)}$ denoting the mass (momentum) part of neutral lepton propagator. The mass insertion behaves as $K_{\mathrm{m}}\simeq m/q^2$ for light states (as is the case of light Majorana neutrinos), while the momentum part $K_{\mathrm{p}}\simeq1/q$ remains finite.

We fix $Q$ by matching Eq.~\eqref{eq:mue-nda} to the light-neutrino rate of Eq.~\eqref{eq:mue-domin}: with the modified SM
vertex, $C_{\textrm{VLL},\alpha i}=-2V_{ud}U_{\alpha i}$, and three light neutrinos with $m_i\ll q$, Eq.~\eqref{eq:mue-nda} reduces to a single term
\begin{equation}\label{eq:mue-light}
\varepsilon_{\textrm{VLL},\textrm{VLL}}=\frac{8\,G_F^2V_{ud}^2\,m_{e\mu}}{q^2}\,,\qquad
R^{\mu^- e^+}_\text{Ti}=\frac{128\,G_F^2V_{ud}^4\,|m_{e\mu}|^2\,Q^6}{q^4}\,.
\end{equation}
Equating it with 
$\kappa\,V_{ud}^4|M_\nu|^2|m_{e\mu}/m_e|^2$, 
and using the rate of~\cite{Domin:2004tk} with the weak vertex
normalised to $G_FV_{ud}$, finally leads to
\begin{equation}\label{eq:mue-Q}
Q^6=\frac{\kappa\,|M_\nu|^2\,q^4}{128\,G_F^2\,m_e^2}\,,
\end{equation}
that is $Q=6.21\,\mathrm{MeV}$ for the values $q=100\,\mathrm{MeV}$ and $|M_\nu|=0.1$ used in~\cite{Berryman:2016slh}\footnote{The mismatch with value $Q=15.6\,\mathrm{MeV}$ of~\cite{Berryman:2016slh} corresponds to a different normalisation convention for the weak vertex factor, $G_F/\sqrt2$.}. 

In the above normalisation, the inputs, momentum $q$ and the light-neutrino NME fix the value of $Q$. Therefore, to capture potential uncertainties, 
in addition to the exclusively relying on the above determination of $Q$ (as the central setting), we further use the NMEs of~\cite{Domin:2004tk} 
with and without short-range correlations. 
In particular, for each we take $q=100\,\mathrm{MeV}$ and another choice of the momentum $q_D$, at which the mass insertion also reproduces the heavy-neutrino rate cited in~\cite{Domin:2004tk}
\begin{equation}\label{eq:mue-qD}
q_D^2\,=\, m_p\,m_e\,\frac{|M_N|}{|M_\nu|}\,.
\end{equation}
The above $q_D$ can be understood in the spirit of the effective momentum of the interpolating formula of~\cite{Faessler:2014kka} for $0\nu\beta\beta$ decays, here applied to
the NMEs of $\mu^-\to e^+$ conversion. 
One finds $q_D\simeq300\,\mathrm{MeV}$, to be compared with $160$--$210\,\mathrm{MeV}$ for $0\nu\beta\beta$ decays in ${}^{76}\mathrm{Ge}$ and ${}^{136}\mathrm{Xe}$. Table~\ref{tab:mue-settings} lists the five described settings; the spread they
induce in final results is taken to be our estimate of the uncertainty.
\renewcommand{\arraystretch}{1.3}
\begin{table}[t]
\centering\small
\begin{tabular}{l c c c c c}
\hline
setting & $q$ [MeV] & $|M_\nu|$ & $|M_N|$ & $Q$ [MeV] & $(q/q_D)^4$\\
\hline
central & 100 & 0.1 & -- & 6.21 & --\\
src & 100 & 0.025 & 5.19 & 3.91 & 0.0101\\
no src & 100 & 0.125 & 22.8 & 6.69 & 0.0131\\
src, $q=q_D$ & 315 & 0.025 & 5.19 & 8.41 & 1\\
no src, $q=q_D$ & 296 & 0.125 & 22.8 & 13.78 & 1\\
\hline
\end{tabular}
\caption{Settings used for the estimates of $\mu^-\to e^+$ conversion rates. The central values of~\cite{Berryman:2016slh} and the NMEs  for ${}^{48}\mathrm{Ti}$ of~\cite{Domin:2004tk} with (src) and without (no src) short-range correlations, each with $q=100\,\mathrm{MeV}$ and
with $q=q_D$ of Eq.~\eqref{eq:mue-qD}. $Q$ follows from Eq.~\eqref{eq:mue-Q}. The last column is the ratio of the
estimate to the heavy-neutrino rate of~\cite{Domin:2004tk}.}
\label{tab:mue-settings}
\end{table}
\renewcommand{\arraystretch}{1.}

We note that the uncertainty prescription above follows from the two approximations leading to Eq.~\eqref{eq:mue-nda}. Firstly, the normalisation $Q$ inherits the uncertainty of the underlying nuclear calculation that fixes it. The treatment of short-range correlations between the two nucleons can lead to changes in $|M_\nu|$ by a factor of five~\cite{Domin:2004tk}, and all rates scale as $|M_\nu|^2$. The second approximation is that a single ``effective'' momentum $q$ replaces an integral over the momentum distribution of the exchanged neutrino, and the different contributions (a light state with a mass insertion, a heavy state with a mass insertion, and the chirality-conserving momentum part) depend on $q$ differently. Both values of $q$ reproduce the light-neutrino rate of~\cite{Domin:2004tk} (on which $Q$ is fixed). For heavy states, $q=100\,\mathrm{MeV}$ only gives a fraction $(q/q_D)^4\simeq0.01$ of the heavy-neutrino rate of~\cite{Domin:2004tk}, while $q=q_D$ fully reproduces it. The chirality-conserving momentum part is not fixed by any nuclear calculation, since the SM vertices of~\cite{Domin:2004tk} give only the mass insertion. Given that the effective momentum is fixed by a nuclear calculation only for the mass insertion, we keep both values, leading to values in an interval bounded 
between $100$ and $300\,\mathrm{MeV}$. We note that the above prescription does not account for the dependence of the nuclear matrix elements on the Lorentz structure of the interactions (e.g. the pion pole of the pseudoscalar case) nor for a hard-neutrino contact term. Both effects would be captured by matching the interactions of Eq.~\eqref{eq:nl-LCCmass} onto nucleon currents in $\chi$EFT (as done in the literature for $0\nu\beta\beta$~\cite{Cirigliano:2017djv,Cirigliano:2018yza,Dekens:2020ttz}), and computing the resulting NMEs for $\mu^-\to e^+$. This is beyond the scope of the current study and is left for a future work. 
Interestingly, the transition connects the ground states of the same nuclei as the $0\nu\beta\beta$ decay of ${}^{48}\mathrm{Ca}$, for which ab initio calculations of the matrix elements exist~\cite{Yao:2019rck,Belley:2020ejd,Novario:2020dmr,Wirth:2021pij}. Extending them to $\mu^-\to e^+$ would provide matrix elements with quantifiable uncertainties, and it is a direction worth exploring in the future.

\section{Collider and pion decay constraints}\label{sec:LHC-pion}
In addition to dedicated searches for low-energy processes (including cLFV and LNV processes), the new physics states at the origin of the $R^{\mu^- e^+}_\text{Ti}$ transition can also be the object of direct searches. For heavier sterile neutrinos, the most relevant constrains emerge from high-energy collider searches (LHC); for lighter $N$ states, new contributions to $\pi^+\to\ell^+N$ can be induced, and these are also very strongly constrained by a number of searches (mostly bounds obtained from the PIENU experiment).

\paragraph{Searches at the LHC: $\pmb{\ell+E_T^{\mathrm{miss}}}$ signatures}
If the new physics responsible for generating the $\nu_R$-LEFT contact interactions is heavier than the EW scale, then a bottom-up matching to $\nu$SMEFT provides a convenient approach to constrain these interactions at colliders. Particularly relevant for our study are the  $\ell+E_T^{\mathrm{miss}}$ signatures at the LHC. 

At the electroweak scale, the coefficients of the $\nu_R$-LEFT match onto $\nu$SMEFT
operators of dimension six and, for the lepton-number-violating ones, onto operators of dimension seven and higher~\cite{delAguila:2008ir,Aparici:2009fh,Bhattacharya:2015vja,Liao:2016qyd,Cirigliano:2017djv,Dekens:2020ttz}.
The dimension-six operators that couple quarks to heavy neutrinos ($N\equiv\nu_R$) are
\begin{equation}\label{eq:nl-ops6}
\begin{aligned}
O_{duNe}&=(\bar d\gamma^\mu u)(\bar N\gamma_\mu e), & O_{QuNL}&=(\bar Qu)(\bar NL),\\
O_{LNQd}&=(\bar L^jN)\,\epsilon_{jk}(\bar Q^kd), & O_{LdQN}&=(\bar L^jd)\,\epsilon_{jk}(\bar Q^kN).
\end{aligned}
\end{equation}
Their tree-level matching with $\nu_R$-LEFT leads to the following relations~\cite{Dekens:2020ttz}
\begin{equation}\label{eq:nl-match6}
\begin{aligned}
\bar c_{VR}&=v^2C_{duNe}^\dagger, & \bar c_{SL}&=v^2C_{QuNL}^\dagger,\\
\bar c_{SR}&=-v^2C_{LNQd}+\frac{v^2}{2}\,C_{LdQN}, & \bar c_T&=\frac{v^2}{8}\,C_{LdQN}\,,
\end{aligned}
\end{equation}
in which flavour indices were omitted for simplicity. Lepton number violating couplings of $\nu_R$ first appear at dimension seven~\cite{Liao:2016qyd,Dekens:2020ttz}
\begin{equation}\label{eq:nl-match7}
O_{dLNuH}=\epsilon_{ij}(\bar dL^i)(N^TCu)\tilde H^j
\,,\end{equation}
and we notice that the associated coefficient $C_{dLNuH}^\dagger$ does contain the $\bar C_{VR}$ coefficients (see Eq.~(\ref{eq:nl-LCC})), 
\begin{equation}\label{eq:nl-match7-bis}
\bar C_{VR}\supset\frac{v^3}{\sqrt2}\,C_{dLNuH}^\dagger\,.
\end{equation}
Below the electroweak
scale, the scalar and tensor operators receive QCD renormalisation group-induced contributions; 
the running leads to order one effects on the associated coefficients~\cite{Jenkins:2017dyc}, which we will subsequently ignore. 

To obtain the relevant constraints, we consider one contact interaction at a time, coupling $\ell=e$ or $\mu$ to $N$ through $\bar c_{VR}$, $\bar c_{SR}$,
$\bar c_{SL}$, $\bar c_{SR}=-\bar c_{SL}$ (for the pseudoscalar combination), and $\bar c_T$, each normalised to be dimensionless.

At the LHC, each of the contact interactions 
leads to a signature $\ell+E_T^{\mathrm{miss}}$ when $N$ escapes the detector. 
A recast of the ATLAS searches for $\ell+E_T^{\mathrm{miss}}$ at $\sqrt s=13\,\mathrm{TeV}$ with
$36\,\mathrm{fb}^{-1}$~\cite{ATLAS:2017jbq}, for the operators of Eq.~\eqref{eq:nl-ops6} has been performed 
in~\cite{Alcaide:2019pnf}, and allows constraining the scale of the NP associated with contact interactions involving the first two lepton families, $\Lambda_e$ and $\Lambda_\mu$. 
For natural ($c=1$) coefficients, these bounds are summarised in Table~\ref{tab:sm-lhc}, and have been derived
under the assumption that the heavy neutrino escapes the detector (for both cases of a Dirac $N$ or a sufficiently long-lived Majorana $N$). 
\renewcommand{\arraystretch}{1.3}
\begin{table}[t]
\centering\small
\begin{tabular}{l l l c c}
\hline
Operator\hspace*{6mm} & coefficient\hspace*{6mm} & structures\hspace*{6mm} & $\Lambda_e$ [TeV] & $\Lambda_\mu$ [TeV]\\
\hline
$O_{duNe}$ & $\bar c_{VR}$ & \textrm{VRR} & 3.0 & 2.5\\
$O_{QuNL}$ & $\bar c_{SL}$ & \textrm{SLR}, \textrm{PS} & 2.8 & 2.3\\
$O_{LdQN}$ & $\bar c_{SR}$, $\bar c_T$ & \textrm{SRR}, \textrm{TRR} & 1.5 & 1.2\\
\hline
\end{tabular}
\caption{Lower bounds on $\Lambda_{e,\mu}$ (in~TeV) for unit coefficients from the recast~\cite{Alcaide:2019pnf} of the ATLAS search
for $\ell+E_T^{\mathrm{miss}}$ ($13\,\mathrm{TeV}$, $36\,\mathrm{fb}^{-1}$)~\cite{ATLAS:2017jbq}, together with the coefficients of Eq.~\eqref{eq:nl-match6} and the relevant associated structures that these apply to.}
\label{tab:sm-lhc}
\end{table}
\renewcommand{\arraystretch}{1.}

\paragraph{Pion decays: $\pmb{\pi^+\to\ell^+N}$}
Lighter sterile states, in particular below the pion threshold (i.e. $M_N<m_\pi-m_\ell$), can also be produced from pion decays $\pi^+\to\ell^+N$. In this case, only the axial part of the quark current ($C_A=\bar c_{VR}-\bar c_{VL}$) and the pseudoscalar part
($C_P=\bar c_{SR}-\bar c_{SL}$) can contribute. The decay rate is given by 
\begin{equation}\label{eq:sm-piwidth}
\begin{split}
\Gamma(\pi^+\to\ell^+N)=\frac{G_F^2f_\pi^2m_\pi^3}{32\pi}\,\lambda^{1/2}(1,\delta_\ell,\delta_N)
\Big\{&|C_A|^2\big[\delta_\ell+\delta_N-(\delta_\ell-\delta_N)^2\big]\\
&+|C_P|^2\,\frac{B^2}{m_\pi^2}\,(1-\delta_\ell-\delta_N)\Big\},
\end{split}
\end{equation}
in which $\delta_x=m_x^2/m_\pi^2$ and
$\lambda(a,b,c)=a^2+b^2+c^2-2(ab+ac+bc)$. In the above, $f_\pi=130.2\,\mathrm{MeV}$ and $B=m_\pi^2/(m_u+m_d)=2.7\,\mathrm{GeV}$~\cite{Cirigliano:2018yza}. Since the pseudoscalar part is not subject to a helicity suppression,  it is enhanced with respect to the axial current by $(B/m_\ell)^2$~\cite{Li:2020lba}.

We implement the relevant constraints in two ways using the ratio $r_\ell=\Gamma(\pi^+\to\ell^+N)/\Gamma_{\mathrm{SM}}(\pi^+\to\ell^+\nu)$, relating the observed decay width to the SM prediction. 
Moreover, taking into account the measurement of the ratio $R_{e/\mu}=\Gamma(\pi\to e\nu)/\Gamma(\pi\to\mu\nu)$~\cite{PIENU:2015seu} allows constraining additional modes, $r_e<3.3\times10^{-3}$ for $M_N<55\,\mathrm{MeV}$. 

We apply the same limit to $r_\mu$ for all
$M_N<m_\pi-m_\mu$ (i.e. for $M_N<33.91\,\mathrm{MeV}$), assuming that the final state muon from $\pi^+\to\mu^+N$, which is stopped in the target like the one from the SM decay ($\pi^+\to\mu^+\nu)$, would be counted in the denominator of $R_{e/\mu}$. 

For $50\,\mathrm{MeV}<M_N<135\,\mathrm{MeV}$, we rely on the  constraints from searches for a peak in the positron spectrum of $\pi^+\to e^+\nu$, which allows establishing bounds on $|U_{eN}|^2$. Here we adopt a conservative approach, and take them at the level of $10^{-7}$~\cite{PIENU:2017wbj,Britton:1992xv}.

\begin{figure}[t!]
    \centering
    \includegraphics[width=0.48\linewidth]{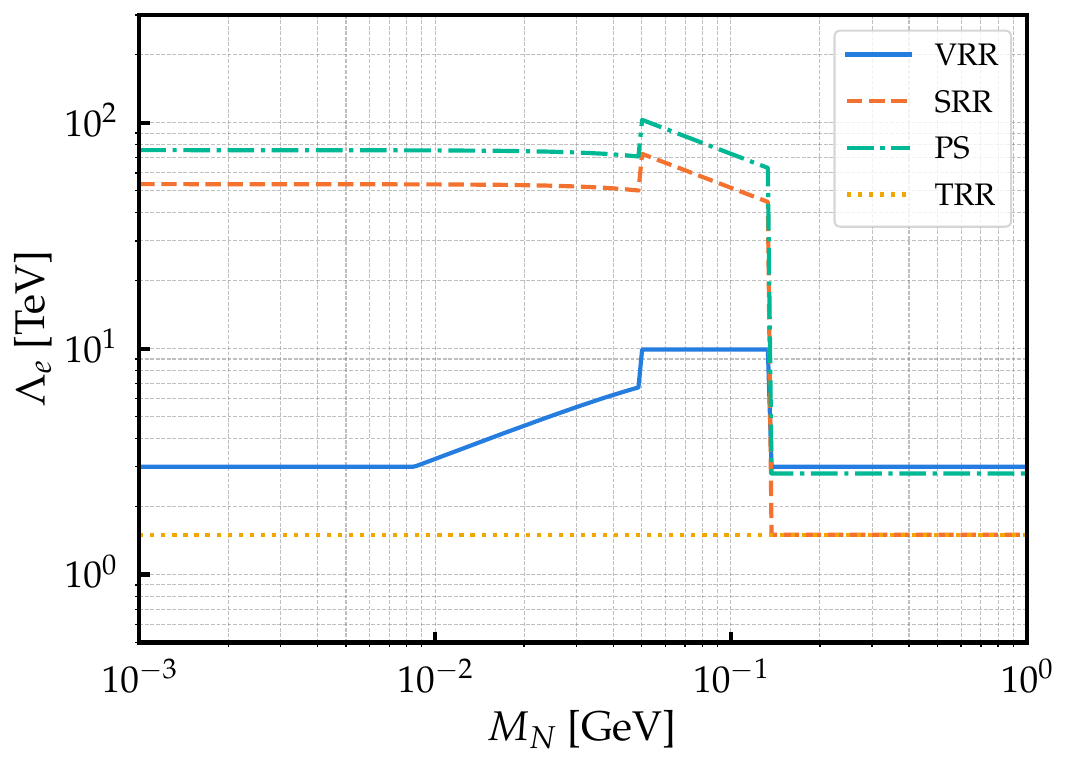}
    \hspace*{4mm}
     \includegraphics[width=0.48\linewidth]{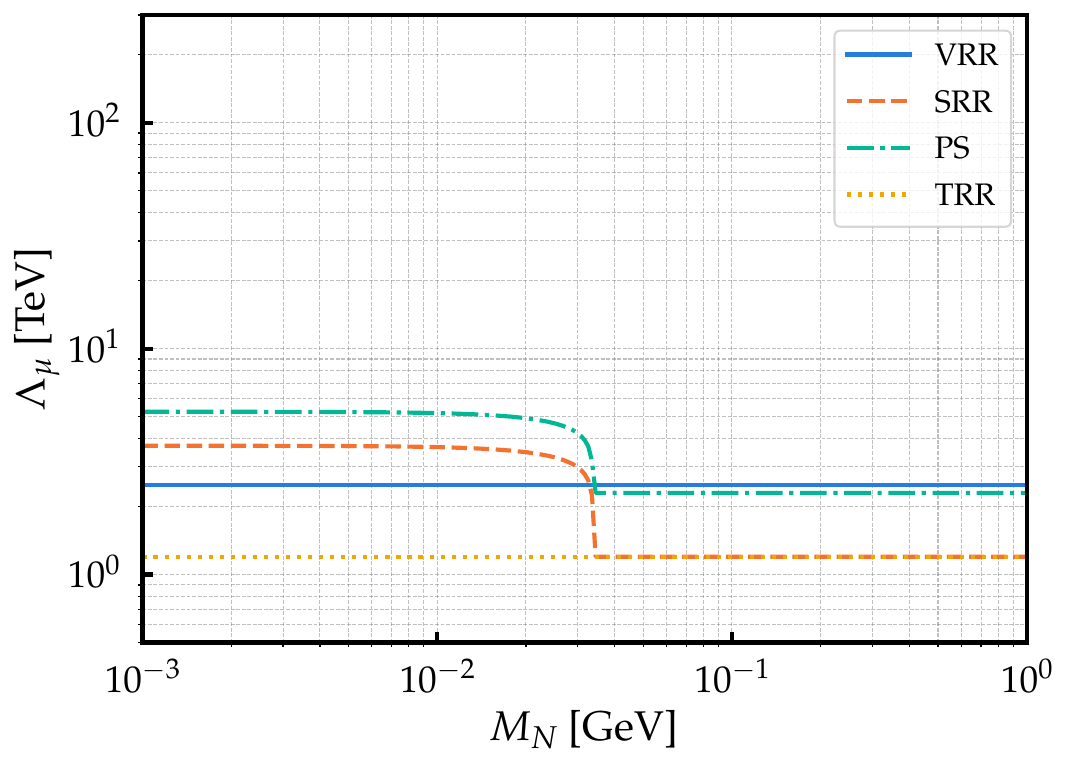}
    \caption{Constraints on $\Lambda_e$ (left) and $\Lambda_\mu$ (right), as inferred from LHC searches and pion decays, versus the mass of the heavy neutrino $M_N$.
    Full (blue), dashed (red), dot-dashed (green) and dotted (yellow) lines respectively denote the contributions of RR vector, scalar, pseudoscalar and tensor contributions, always under the assumption of single operator dominance.      }
    \label{fig:LHC-pion:boundsLambda}
\end{figure}

We summarise the bounds on the scale of the new mediators in Figure~\ref{fig:LHC-pion:boundsLambda}, where we present the constraints on $\Lambda_e$ and $\Lambda_\mu$, under the assumption of single operator dominance (i.e., setting all other contributions to zero except the one under scrutiny), for natural values of the couplings ($c=1$).
The distinct thresholds for the RR vector, scalar and pseudoscalar contributions reflect the most constraining bounds previously discussed (pion decays to heavy neutrinos, and indirect constraints on $|U_{eN}|^2$). 
Once the mass of the heavy neutrino is to large to prevent production in  $\pi^+\to\ell^+N)$ decays, the LHC bounds (summarised in Table~\ref{tab:sm-lhc}) apply.

\section{EFT results: single Majorana fermion in the mass-insertion limit}\label{sec:results:EFT}

Following the discussion of Section~\ref{sec:EFT}, we now use the $\nu_R$-LEFT formalism to assess whether the new topologies of Figure~\ref{fig:contacts} can lead to observable contributions to $R^{\mu^- e^+}_{\mathrm{Ti}}$. We begin here with the simplest limit. A single Majorana state $N$ of mass $M_N$ is exchanged, with contact interactions described by the formalism of Section~\ref{sec:nuREFT}. Both contact interactions conserve lepton number and couple to $\nu_R$, as in panel~(c) of Figure~\ref{fig:contacts}. Lepton number is then violated only by the Majorana mass of $N$, so that only the mass insertion contributes. We switch on one Lorentz structure at a time, with the same structure at both vertices: these are the VRR, SRR, PS and TRR structures of Section~\ref{sec:LHC-pion}. The Majorana mass of $N$ and the electron contact also induce $0\nu\beta\beta$ decay, as in  panel~(a) of Figure~\ref{fig:contacts}. We impose $0\nu\beta\beta$ decay limits, together with the LHC and pion-decay bounds discussed in the previous section, and compare the resulting rates with the benchmark sensitivity $R_\ast=10^{-16}$. 

\begin{figure}[h]
    \centering
    \includegraphics[width=0.48\linewidth]{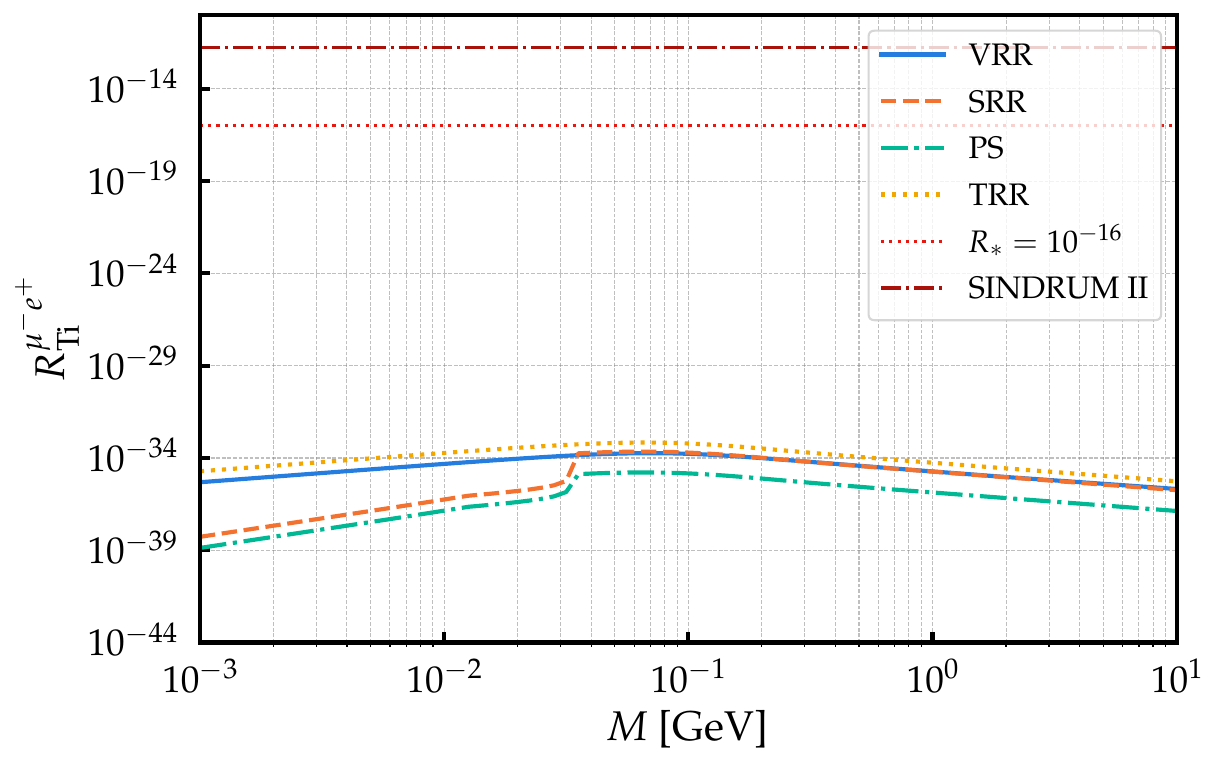}\hspace*{6mm}
    \includegraphics[width=0.48\linewidth]{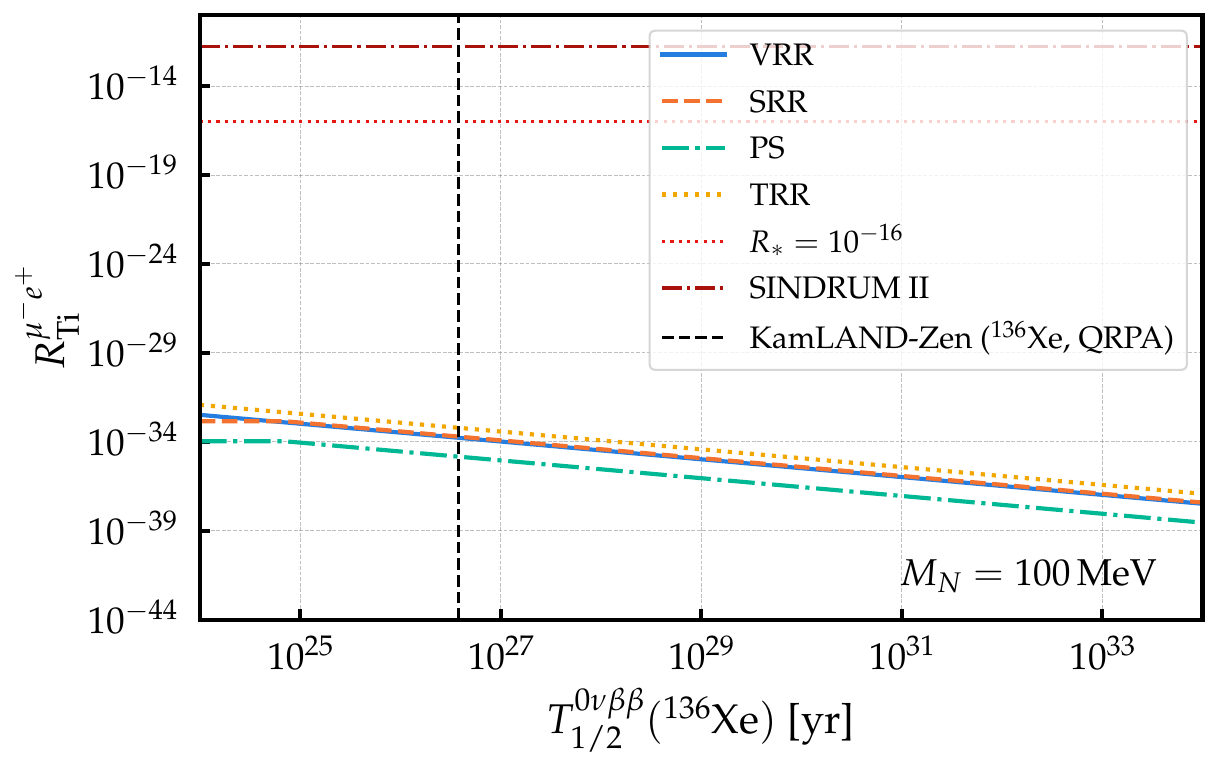}
    \caption{On the left, maximal contributions of relevant operators (RR vector, scalar, pseudoscalar and tensor) to $R^{\mu^- e^+}_\text{Ti}$ as a function of the mass of the exchanged heavy neutrino, $M_N$, under the assumption of single operator dominance. On the right, maximal contributions of relevant operators (RR vector, scalar, pseudoscalar and tensor) to $R^{\mu^- e^+}_\text{Ti}$ vs. the expected contributions to the half-life of $^{136}$Xe nuclei, $T^{0\nu}_{1/2}$. We have taken $M_N=100$ MeV.
    Line and colour code as in Figure~\ref{fig:LHC-pion:boundsLambda}. Additional horizontal and vertical lines denote current bounds and future sensitivities.    }
    \label{fig:EFTresults:RvsM:RvsHalf}
\end{figure}

The left panel of Figure~\ref{fig:EFTresults:RvsM:RvsHalf} shows the largest conversion rate allowed by various bounds as a function of $M_N$. The rates peak for $M_N\simeq50$--$100$~MeV, close to the typical momentum transfer $q$. For the VRR and TRR structures, the rate grows linearly with $M_N$ below the peak and falls as $1/M_N$ above a few hundred MeV. This behaviour reflects the mass insertion scenario, which drives both processes. Bounds from $0\nu\beta\beta$ decays  force $\Lambda_e^4$ to scale like the mass insertion; on the other hand, the conversion rate is proportional to the square of the mass insertion over $\Lambda_e^4$, so it retains a single power of mass insertion. This power grows as $M_N$ for $M_N\ll q$ and falls as $1/M_N$ for $M_N\gg q$, as expected. For the SRR and PS structures below about 15~MeV, the pion bounds on $\Lambda_e$ are stronger than those from $0\nu\beta\beta$ decays. Both scales are then independent of $M_N$, and the rate grows as $M_N^2$. The SRR and PS curves also show a jump at $M_N\simeq35$~MeV, where the mode $\pi^+\to\mu^+N$ closes. Below this threshold, the pseudoscalar part of $\pi^+\to\mu^+N$ is not helicity suppressed. Pion decays thus constrain the scalar and pseudoscalar muon contact interaction in a much more stringent way than LHC bounds. For the VRR structure, the pion bound on the muon contact stays weaker than the LHC bound, and its curve shows no such step. The tensor structure gives the largest contribution to the $\mu^- \to e^+$ rate over the whole mass range. Since tensor currents do not contribute to $\pi^+\to\ell^+N$, the muon contact interaction is only bounded by the LHC limits, $\Lambda_\mu>1.2$~TeV. The pseudoscalar structure is associated with the smallest rates, because the electron contact interaction is the one most severely constrained by $0\nu\beta\beta$ decay bounds.

The right panel of Figure~\ref{fig:EFTresults:RvsM:RvsHalf} shows the correlation of $\mu^- \to e^+$  with $0\nu\beta\beta$ decay for $M_N=100$~MeV, displaying the largest conversion rates as a function of the ${}^{136}$Xe half-life (induced by the electron contact interaction). Here $\Lambda_\mu$ is set at its LHC or pion bounds, while $\Lambda_e$ is varied. The half-life scales as $\Lambda_e^8$ and the conversion rate as $\Lambda_e^{-4}$, so the rate falls as $(T^{0\nu}_{1/2})^{-1/2}$. At the KamLAND-Zen limit, the conversion rates lie between about $10^{-35}$ and $10^{-33}$. At short half-lives, the SRR and PS curves flatten, because the pion bounds on $\Lambda_e$ super-seed those from  $0\nu\beta\beta$ decays. Next-generation searches aim at half-lives of order $10^{28}$~yr~\cite{Agostini:2022zub}: in the event of a future observation at the limit, this would imply a conversion rate of at most about $10^{-34}$. Even an observation of $0\nu\beta\beta$ decay would therefore not imply a potentially observable $\mu^-\to e^+$ conversion. The largest rate, about $10^{-33}$, is reached by the tensor structure for $M_N\simeq50$--$100$~MeV, which still lies about seventeen orders of magnitude below $R_\ast$.

Switching on several structures at once could weaken the constraints from $0\nu\beta\beta$ decays through cancellations, at the price of fine-tuning. The rates would then be bounded by the LHC and pion constraints alone. We therefore conclude that a single Majorana $N$ with lepton number conserving contacts cannot produce an observable conversion rate. This limit corresponds to the filled circles in the left column of Figure~\ref{fig:Energy_scale_pion_bounds}.

\section{Benchmark models of NP: illustrative examples}\label{sec:results:benchmark:models}

Following the prospective information that can be inferred from the effective approach described in the previous section (relying on the  $\nu_R$-LEFT framework), it is interesting to consider and explore complete models of NP, featuring the most relevant ingredients already identified. In particular, we consider a small set of minimal, simple extensions of the SM, with sizeable sources of LNV and cLFV associated to the $\mu-e$ sector.
 
\subsection{Majorana sterile neutrinos and the special case of type-I seesaw}\label{sec:majorana}
Majorana sterile neutrinos provide one of the most minimal realisations of lepton number violation. They appear naturally in the type-I seesaw mechanism~\cite{Minkowski:1977sc,Yanagida:1979as,Gell-Mann:1979vob,Mohapatra:1979ia,Schechter:1980gr}, where they generate the light-neutrino masses. Here we consider two realisations corresponding to two very distinct physical limits. In the first, one Majorana $N$ couples to the charged leptons through contact interactions. In the second, the sterile states only mix with the active neutrinos, and the SM charged current acts at both vertices.

\paragraph{Single Majorana $N$ with a contact interaction at each vertex}\label{sec:oneN}
This is the most minimal scenario: a single Majorana $N$ of mass $M$ couples to both the electron and the muon through contact interactions, with scales $\Lambda_e$ and $\Lambda_\mu$, respectively (and it is assumed that the light neutrinos do not mix with $N$). Both vertices couple to $\nu_R$, so only the mass insertion contributes. (This is the scenario corresponding to Section~\ref{sec:results:EFT}). The Majorana mass of $N$ also drives $0\nu\beta\beta$ decays, with the electron contact interaction entering twice. As a consequence, the constraints from $0\nu\beta\beta$ decay push $\Lambda_e$ to $40$--$120\,\mathrm{TeV}$, far above the corresponding LHC and pion decay bounds. The conversion rate then remains at least 17 orders of magnitude below $R_\ast$, cf.~Figure~\ref{fig:EFTresults:RvsM:RvsHalf}. (Regarding the final discussion which will be held in Section~\ref{sec:final-discussion}, we notice that this
scenario gives the filled circles in the left column of Figure~\ref{fig:Energy_scale_pion_bounds}.)

\paragraph{The type-I seesaw}\label{sec:typeI}
In this case the sterile states are allowed to mix with the active neutrinos, and only the SM charged current acts on both vertices: $C_{\textrm{VLL},\alpha i}=-2V_{ud}\,U_{\alpha i}$. With three sterile states, Eq.~(\ref{eq:mue-nda}) gives 
\begin{equation}\label{eq:typeIeps}
  \varepsilon \, =\,
  8\,G_F^2\,V_{ud}^2\,\sum_{i=1}^{6}U_{ei}\,U_{\mu i}\,\frac{m_i}{q^2+m_i^2}\,,
\end{equation}
where the sum runs over the three light and the three heavy states. Moreover, recalling that in the Type I seesaw there is no Majorana mass term for the active (left-handed) neutrinos $M_L=0$, one then has  
\begin{equation}\label{eq:typeIzero}
  \sum_{i=1}^{6}U_{ei}U_{\mu i}\,m_i=0\,,
\end{equation}
which corresponds to the $e\mu$ element of Eq.~(\ref{eq:nl-typeI}), and its $ee$ element suppresses $0\nu\beta\beta$ decay in the same way. Contributions of states much lighter than $q$ therefore cancel against each other. For $M\ll q$, the contribution of all 
six states is inferior to that of the
three light neutrinos alone. For $M\gg q$, the rate is simply that of the light-neutrino contribution, plus a heavy term proportional to $\sum_N U_{eN}U_{\mu N}/M_N$.

An upper bound on the rate follows without the need to specify the heavy mass spectrum. We take one $N$ with mixings $|U_{eN}|^2$ and $|U_{\mu N}|^2$ at the maximum allowed values from the global fit~\cite{Blennow:2023mqx}, respectively $2.8\times10^{-3}$ and $2.8\times10^{-4}$. Further neglecting the cancellations discussed above, one is led to
\begin{equation}\label{eq:envelope}
  R_{\mathrm{env}}(M)\,=\,\frac{2}{G_F^2}\,Q^6\Big[8\,G_F^2\,V_{ud}^2\,\big(|U_{eN}|^2\,|U_{\mu N}|^2\big)^{1/2}\,K_{\mathrm{m}}(M)\Big]^2.
\end{equation}
Equation.~(\ref{eq:typeIeps}) corresponds to a sum of 
individual neutrino contributions, each with $K_{\mathrm{m}}(M_N)\le K_{\mathrm{m}}(q)$. Moreover, $\sum_N|U_{eN}U_{\mu N}|\le(\sum_N|U_{eN}|^2\sum_N|U_{\mu N}|^2)^{1/2}$. The maximum of $R_{\mathrm{env}}$ thus bounds every model that respects the maximal values for the mixings $|U_{(e, \mu)N}|$, independently of the number of heavy states.

\begin{figure}[h]
    \centering
    \includegraphics[width=0.48\linewidth]{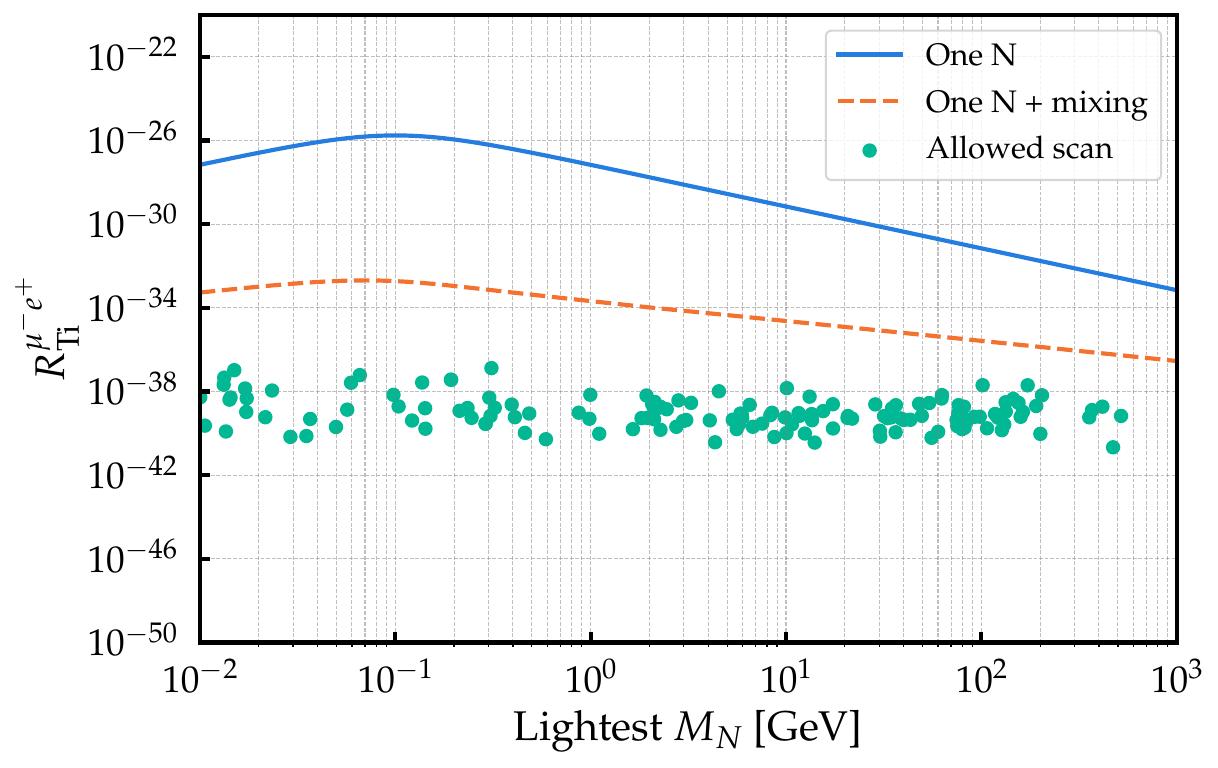}\hspace*{4mm}
    \includegraphics[width=0.42\linewidth]{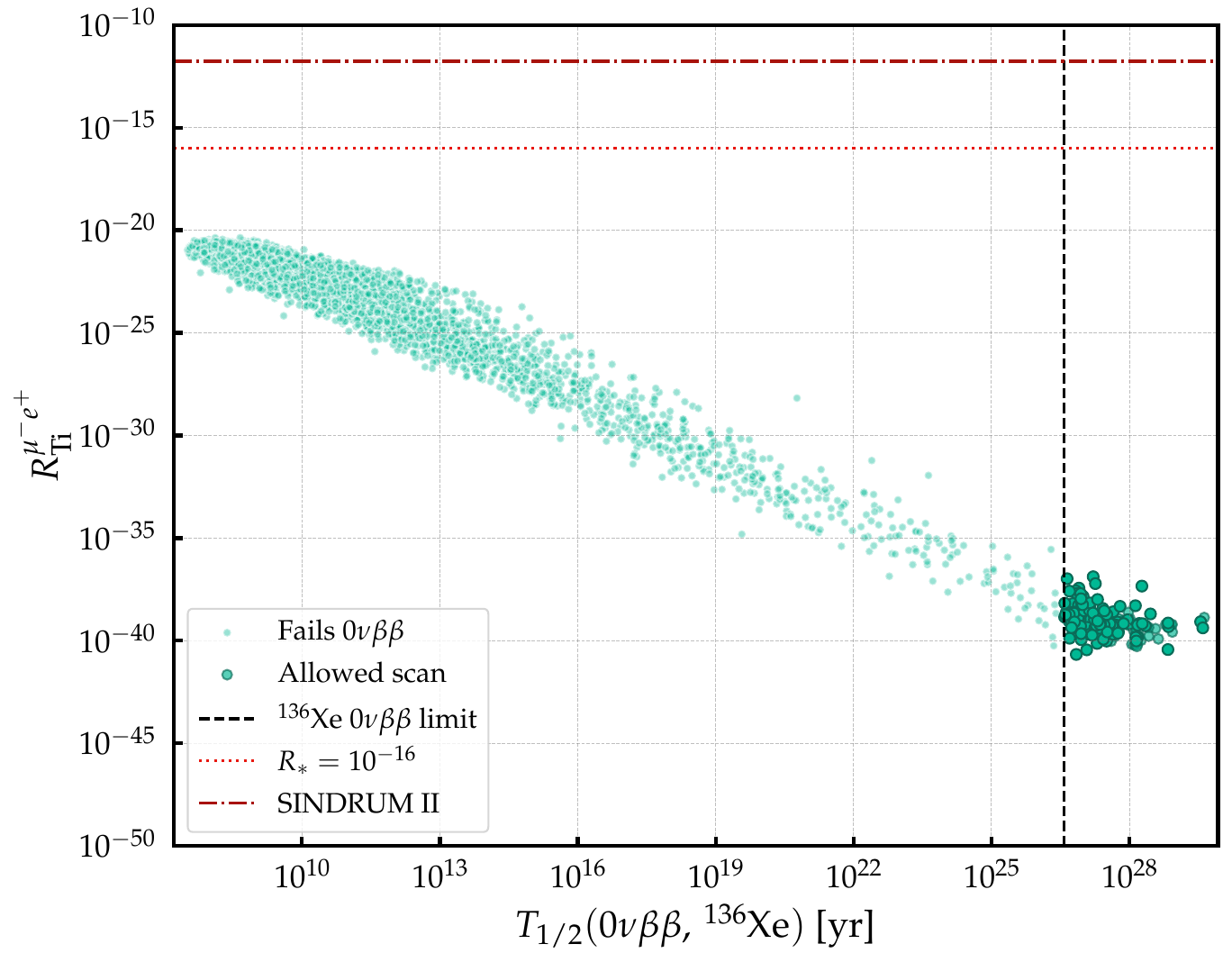} 
    \caption{Majorana sterile neutrinos: the left panel presents $R^{\mu^- e^+}_{\mathrm{Ti}}$ as a function of the mass of the lightest heavy state, $M_N\equiv m_4$. The lines show the envelope of Eq.~(\ref{eq:envelope}) for one Majorana state $N$, without a type-I cancellation. For the solid (blue) line, $|U_{eN}|^2$ and $|U_{\mu N}|^2$ sit at the maximum allowed values of~\cite{Blennow:2023mqx}. The dashed (orange) line also corresponds to the $0\nu\beta\beta$ bound on $|U_{eN}|^2$ in the 3+1 scenario. The points correspond to  complete type-I realisations with three heavy states that pass all constraints. The benchmark $R_\ast=10^{-16}$ lies beyond the display range of $R^{\mu^- e^+}_{\mathrm{Ti}}$. In the right panel, we show the correlation between $R^{\mu^- e^+}_{\mathrm{Ti}}$ and the $0\nu\beta\beta$ half-life of ${}^{136}$Xe for type-I realisations. Light points fail the KamLAND-Zen limit~\cite{KamLAND-Zen:2024eml}, denoted by the vertical dashed line. Dark points pass all constraints. The dotted and dash-dotted horizontal lines correspond to  $R_\ast=10^{-16}$ and to the SINDRUM~II limit. 
    }
    \label{fig:typeI:RvsM:Rvs02nubeta}
\end{figure}

The left panel of Figure~\ref{fig:typeI:RvsM:Rvs02nubeta} displays the envelope (cf. Eq.~(\ref{eq:envelope})) as a function of the mass of the lightest heavy state. The solid line peaks at $R=1.8\times10^{-26}$ for $M\simeq100\,\mathrm{MeV}$, at which the mass insertion is maximal. 
The dashed line also reflects the $0\nu\beta\beta$ bound on $|U_{eN}|^2$ in the 3+1 scenario. Its maximum drops to $2.1\times10^{-33}$ at $M\simeq71\,\mathrm{MeV}$, and continuously diminishes (albeit less abruptly) for large $M$, since the $0\nu\beta\beta$ bound on $|U_{eN}|^2$ weakens as $M$ grows. The points correspond to a random scan of type-I realisations with three heavy states that pass all constraints. The right panel of Figure~\ref{fig:typeI:RvsM:Rvs02nubeta} offers an insight to the smallness of the values of $R^{\mu^- e^+}_{\mathrm{Ti}}$. From the joint behaviour of the LNV conversion rate against the $0\nu\beta\beta$ half-life of ${}^{136}$Xe, it is manifest that the two observables exhibit a  strong exclusivity, and we recall that both are driven by the same heavy states through the same mass insertion. The largest rates in the scan, $R^{\mu^- e^+}_{\mathrm{Ti}}$ around $10^{-20}$, are associated to half-lives of about $10^{8}$~yr, and the KamLAND-Zen limit~\cite{KamLAND-Zen:2024eml} only allows the viability of points with rates below about $10^{-37}$.

Majorana sterile neutrinos therefore cannot produce an observable conversion rate. Relying on contact interactions, $0\nu\beta\beta$ decay forces the rate to lie at least 17 orders of magnitude below $R_\ast$. For the cases of only mixing, even the envelope approach (Eq.~(\ref{eq:envelope})) stays ten orders of magnitude below $R_\ast$, before imposing  $0\nu\beta\beta$ decay bounds. Thus, type-I realisations remain at the level of the light-neutrino contribution.

\subsection{Scenario with $\pmb{L_e-L_\mu}$ symmetry protected Dirac pair}\label{sec:mue}
As it was clear from the previous subsection, for Majorana sterile neutrinos, the constraints from $0\nu\beta\beta$ decays on the electron contact interactions are too severe. A lepton flavour based symmetry could provide a way around this severe constraint, and a particularly interesting combination would be $X=L_e-L_\mu$, which has been discussed as an anomaly-free U(1) of the SM in the literature, see e.g.~\cite{He:1990pn}.\footnote{Here we use it only as a global symmetry to avoid non-minimality due to the additional degrees of freedom.} This global symmetry forbids $0\nu\beta\beta$ decay, with $\Delta X=2$, but allows for $\mu^-\to e^+$ conversion, with $\Delta X=0$, thus identifying this process as the leading signal of lepton number violation.

We assume that two sterile fields with $X(N_e)=+1$ and $X(N_\mu)=-1$ form a Dirac pair of mass $M$. In the basis $(\nu_e,\nu_\mu,\nu_\tau,N_e^c,N_\mu^c)$ the mass matrix is given by
\begin{equation}\label{eq:texture}
  M_\nu=\begin{pmatrix}
  0 & m_0 & 0 & a & 0\\
  m_0 & 0 & 0 & 0 & b\\
  0 & 0 & m_\tau & 0 & 0\\
  a & 0 & 0 & \delta_e & M\\
  0 & b & 0 & M & \delta_\mu
  \end{pmatrix}\,,
\end{equation}
where $a$, $b$, $M$, $m_0$ and $m_\tau$ conserve $X$, while $\delta_e$ and $\delta_\mu$ can break it softly. The electron couples to $N_e$ and the muon to $N_\mu$ through a contact interaction with coefficients $v^2/\Lambda_e^2$ and $v^2/\Lambda_\mu^2$.

\begin{figure}[t!]
    \centering
    \includegraphics[width=0.48\linewidth]{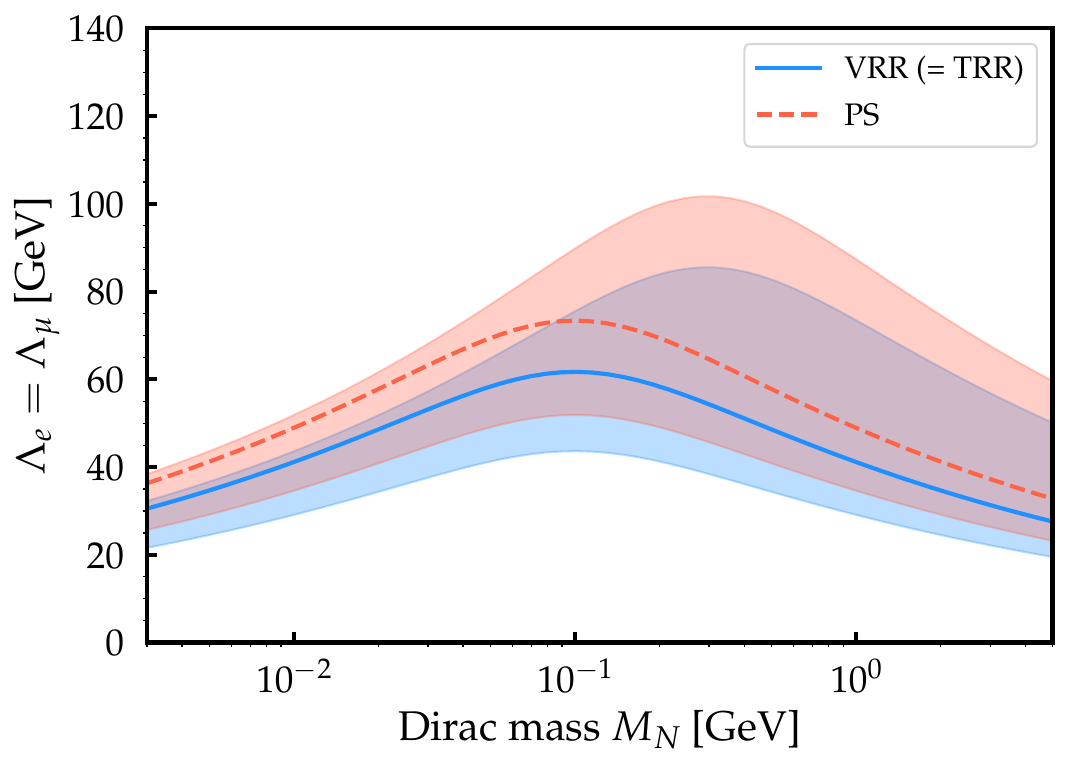}\hspace*{4mm}
    \includegraphics[width=0.48\linewidth]{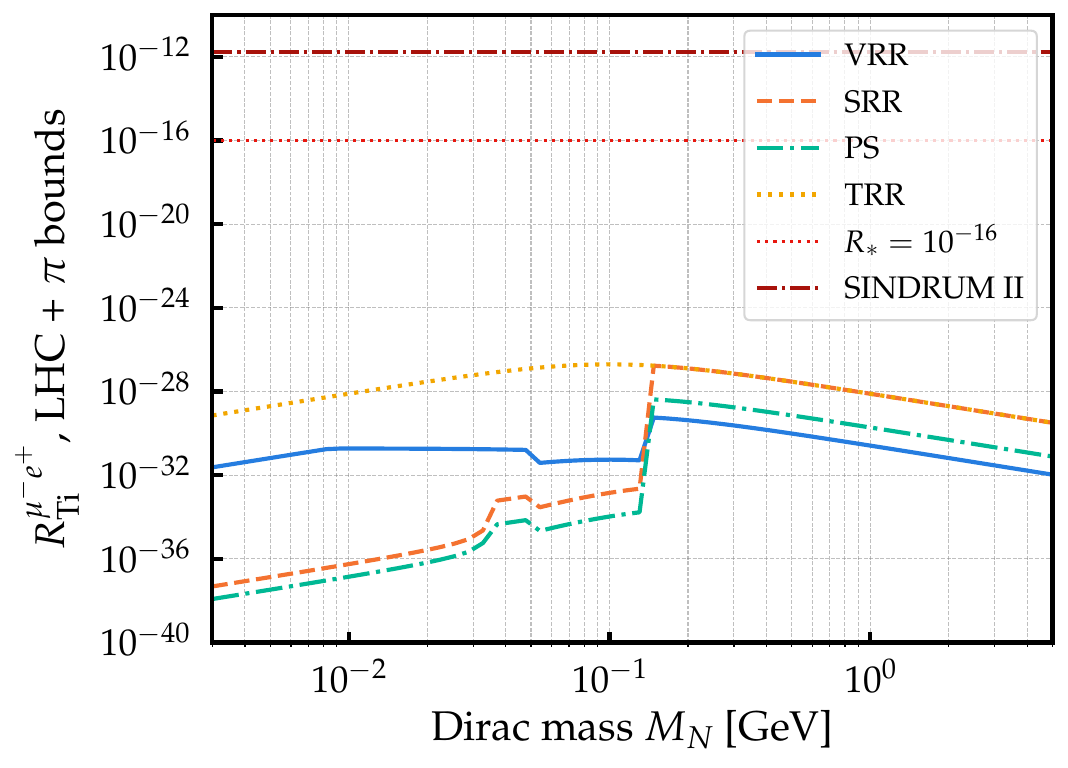}
    \caption{$L_e-L_\mu$ symmetry: the left panel shows the scale of the two contact interactions, $\Lambda_e=\Lambda_\mu$, needed for $R^{\mu^- e^+}_{\mathrm{Ti}}=R_\ast=10^{-16}$. Only the mass insertion contributes, so the rate peaks for $M_N$ close to the momentum transfer. Lines show the central setting, and bands the spread over the settings of Table~\ref{tab:mue-settings}. The VRR line also holds for TRR. The right panel shows the largest conversion rate allowed by LHC and pion decay bounds (for the central setting). Colours and line types denote the common Lorentz structure of the two contacts. The abrupt steps near 35~MeV and 140~MeV reflect the closing of $\pi^+\to\mu^+N$ and $\pi^+\to e^+N$ decay modes. The dotted and dash-dotted lines correspond to $R_\ast=10^{-16}$ and to the SINDRUM~II limit. }
    \label{fig:LeLmu:reach:rate}
\end{figure}
For $\delta_e=\delta_\mu=0$ and $a,b\ll M$, the sterile block can be diagonalised by
\begin{equation}\label{eq:takagipair}
  U_s=\frac{1}{\sqrt2}\begin{pmatrix}1&i\\1&-i\end{pmatrix},\qquad
  U_s^T\begin{pmatrix}0&M\\M&0\end{pmatrix}U_s=\begin{pmatrix}M&0\\0&M\end{pmatrix}.
\end{equation}
The Dirac pair is thus composed of two Majorana states of mass $M$ with opposite CP parities. The contributions of each of the two states cancel in the $0\nu\beta\beta$ decay amplitude and add up in $\mu^-\to e^+$ conversion. The mass-basis couplings of Eq.~(\ref{eq:nl-Cmass}) carry $U^*$, which does not change the absolute value. Both contact interactions allow couplings to $\nu_R$, so the mass insertion contributes with $\varepsilon=G_e\,G_\mu M/(q^2+M^2)$. Here $G_\ell=\sqrt2\,G_F\,v^2/\Lambda_\ell^2=1/\Lambda_\ell^2$ corresponds to the couplings associated with the contact interactions.
This corresponds to the rate of one Majorana $N$ (as discussed in Section~\ref{sec:oneN}), but in this case without $0\nu\beta\beta$ decay. Adding Majorana masses $\delta_e$ or $\delta_\mu$ would break $X$ and re-introduce contributions to $0\nu\beta\beta$ decays.

The left panel of Figure~\ref{fig:LeLmu:reach:rate} displays the scales needed to reach $R_\ast$, assuming $\Lambda_e=\Lambda_\mu$. Since 
$R^{\mu^- e^+}_{\mathrm{Ti}}\propto(\Lambda_e\Lambda_\mu)^{-4}$, the generalisation to the case of distinct $\Lambda_\ell$ scales can be easily performed by simply using their product. The rate follows the mass insertion, so the reach for $R^{\mu^- e^+}_{\mathrm{Ti}}$ peaks at $M\simeq q$. Note that the case of a pseudoscalar contact interaction shows a slight enhancement w.r.t. other cases, since it involves two scalar structures at each vertex, leading to four equal terms in Eq.~(\ref{eq:mue-nda}). The right panel of Figure~\ref{fig:LeLmu:reach:rate} displays the largest rate allowed by the LHC and pion decay bounds discussed in Section~\ref{sec:LHC-pion}. Below the pion threshold, the tensor structure gives the largest rate. Tensor currents do not contribute to $\pi^+\to\ell^+N$, so they are only bounded by LHC bounds. The vector structure is also weakly constrained by pion decays at small $M$, since its axial part is helicity suppressed. The scalar and pseudoscalar structures are the most constrained, since the pseudoscalar part of pion decay is not helicity suppressed. The abrupt evolutions near 35~MeV and 50~MeV follow from the closing of $\pi^+\to\mu^+N$ decays, and from the change between the two $\pi^+\to e^+N$ constraints. Above $M\simeq m_\pi$, both pion decay channels are closed and only LHC bounds remain applicable. The largest rate is about $2\times10^{-27}$, reached both by TRR and SRR near $M\simeq q$. Within the uncertainty band it stays below a few times $10^{-26}$.

As manifest from the above discussion, evading the stringent constraints from $0\nu\beta\beta$ decays does not render the $\mu^- \to e^+$ conversion observable. Observable rates would require $\Lambda\simeq45$--$100$~GeV, and such regimes are clearly excluded by LHC bounds ($1.2$--$3\,\mathrm{TeV}$ as in Table~\ref{tab:sm-lhc}).

\subsection{Scenario with conversion rate dominated by neutral mediator momentum}\label{sec:lnv}
In the previous two scenarios, the $\mu^- \to e^+$
conversion was induced through the mass insertion contributions. For relatively light states, this is suppressed by $M/q$. An alternative possibility is that lepton number is instead violated by one of the contact interactions. The conversion rate then does not depend on the mass of the mediator, but rather on the momentum part of the propagator. The scenario can also naturally arise from the $\nu$SMEFT, e.g. where lepton-number-violating couplings of $\nu_R$ first appear at dimension seven~\cite{Liao:2016qyd,Dekens:2020ttz,Fridell:2023rtr}.

In this scenario, we assume that a neutral fermion $N$, with $L_e=+1$, couples to the electron through an LNC contact interaction, with $\bar c_X$ (and $\nu_R$). It couples to the muon through a $\Delta L=2$ LNV contact interaction, with $\bar C_Y$ (and $\nu_R^c$).  The lepton number assignments then forbid a Majorana mass for $N$ and thus any contribution to $0\nu\beta\beta$ decays. The two vertices couple to opposite chiralities of $N$ at the electron and muon vertices, cf.\ Eq.~(\ref{eq:nl-Cmass}), so that only the momentum part of Eq.~(\ref{eq:mue-kernels}) then contributes
\begin{equation}\label{eq:lnveps}
  \varepsilon\,=\,G_e\,G_\mu\,\frac{q}{q^2+M^2}\, .
\end{equation}
The field $N$ can be a Weyl fermion or form a Dirac pair of mass $M$ with another neutral fermion that does not couple to the charged leptons. 

\begin{figure}[t!]
    \centering
    \includegraphics[width=0.48\linewidth]{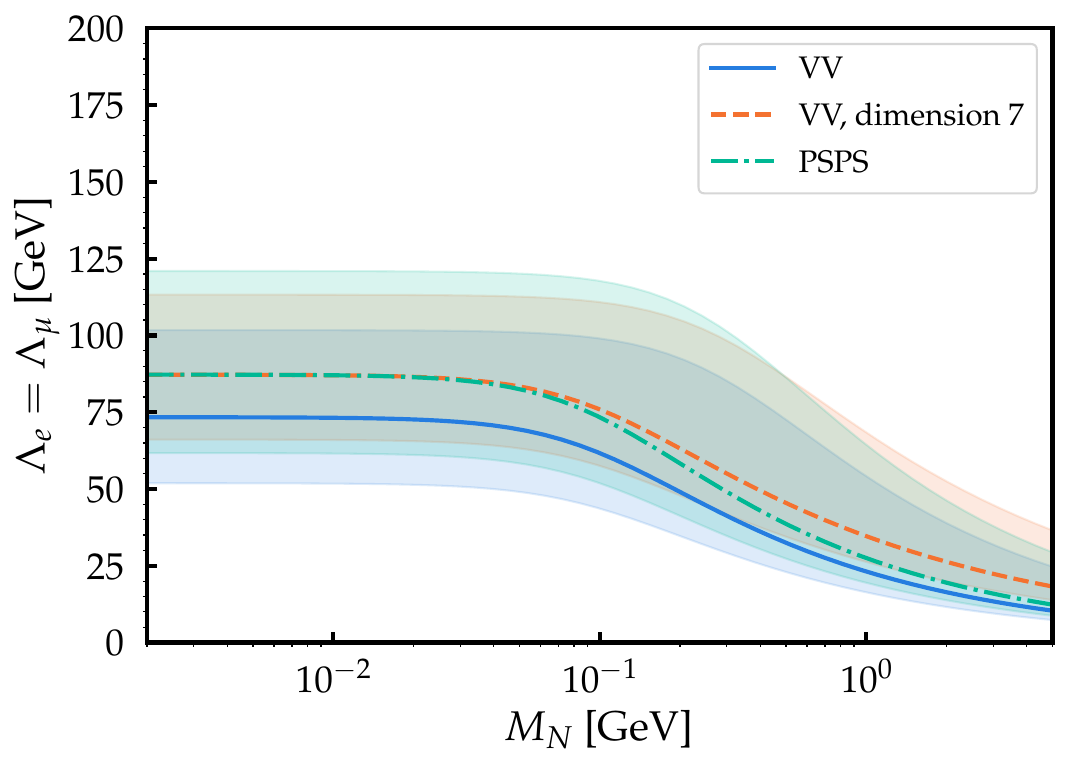}\hspace*{4mm}
    \includegraphics[width=0.48\linewidth]{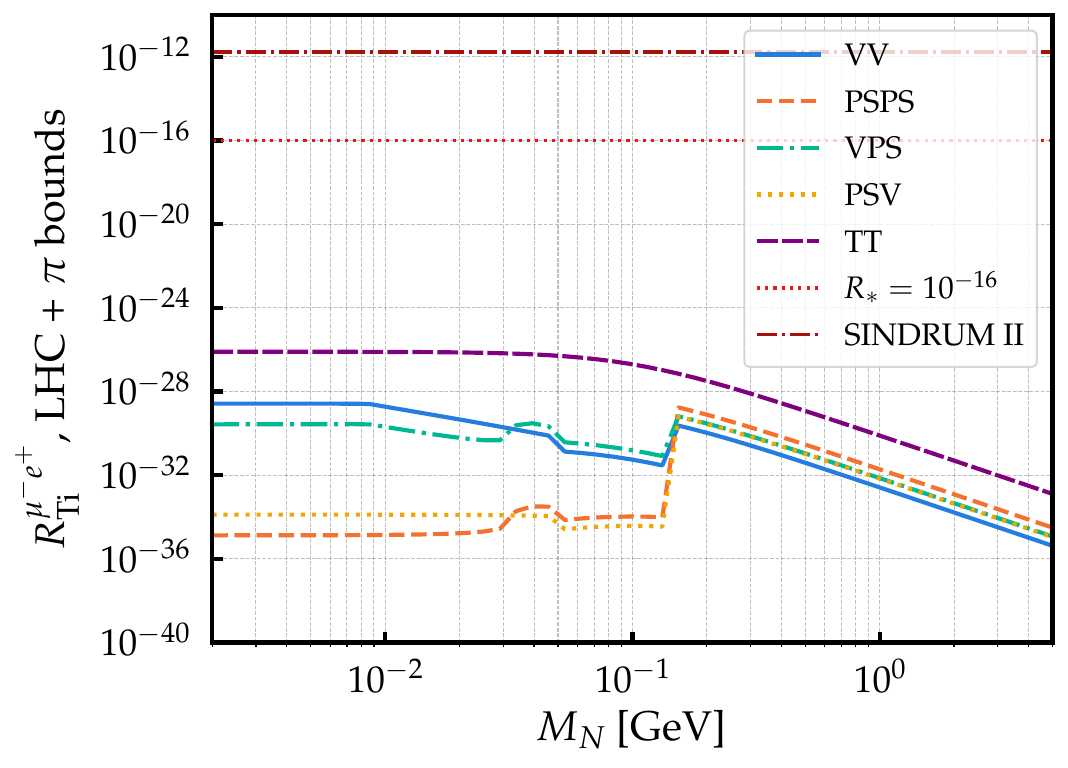}
    \caption{Scenario with one LNC and one LNV contact interactions: the left panel shows the scale of the two contacts, $\Lambda_e=\Lambda_\mu$, as required to have $R^{\mu^- e^+}_{\mathrm{Ti}}=R_\ast=10^{-16}$. The dashed line normalises the muon vertex through the dimension-seven operator of Eq.~(\ref{eq:dim7}). The coloured lines show the central setting, and the bands denote the spread over the settings in Table~\ref{tab:mue-settings}. The right panel displays the largest conversion rate allowed by LHC and pion decay bounds, for the central setting. The labels give the structures at the electron and muon vertices, respectively. The dotted and dash-dotted lines correspond to $R_\ast=10^{-16}$ and to the SINDRUM~II limit.}
    \label{fig:LNCLNV:reach:rate}
\end{figure}

At the LEFT level, the muon contact interaction can be expressed as $G_\mu=1/\Lambda_\mu^2$, and $R\propto\Lambda^{-8}$ for $\Lambda_e=\Lambda_\mu=\Lambda$. Such an interaction can arise from a dimension-seven SMEFT operator
\begin{equation}\label{eq:dim7}
  O_{dL\nu uH}\,=\,\epsilon_{ij}(\bar dL^i)(\nu_R^TCu)\tilde H^j,\qquad \bar C_{VR}\supset\frac{v^3}{\sqrt2}\,C_{dL\nu uH}^\dagger.
\end{equation}
Setting $C_{dL\nu uH}=1/\Lambda'{}_{\mu}^{3}$ gives
\begin{equation}\label{eq:G7}
  G_\mu=\sqrt2\,G_F\,\bar C_{VR}=\frac{v}{\sqrt2\,\Lambda'{}_{\mu}^{3}}\, .
\end{equation}

The left panel of Figure~\ref{fig:LNCLNV:reach:rate} shows the scale required to attain $R_\ast$. For $M\ll q$, the momentum part does not depend on $M$, and the behaviour is flat. The PSPS structure is again slightly enhanced for the same reason as in the previous scenario. Above $M\simeq q$, the momentum part falls as $q/M^2$, and the new physics scale required becomes increasingly smaller. The dimension-seven SMEFT normalisation provides sensitivity at the sub-electroweak scale for $\Lambda’$, at which the $\nu$SMEFT validity breaks down. The right panel of Figure~\ref{fig:LNCLNV:reach:rate} displays the largest rate allowed by LHC and pion decay bounds. The tensor structure TT again dominates, since pion decays do not constrain it. For $M\ll q$, the corresponding TT  rate is about $8\times10^{-27}$ (in the central setting of Table~\ref{tab:mue-settings}). Within the uncertainty band, it can  reach up to about $10^{-25}$. Pseudoscalar contacts are strongly constrained by pion decays. Contributions from VPS lie well above PSV because the pion bound on the electron contact interaction is much stronger than that on the muon contact interaction, 
cf.~Figure~\ref{fig:LHC-pion:boundsLambda}. Above the pion threshold, only LHC bounds remain applicable.

Among the three benchmark models considered, 
this scenario clearly offers the most promising prospects, potentially with the largest 
$\mu^- \to e^+$ conversion rates. However, the latter still remain at least nine orders of magnitude below $R_\ast$. An observable rate would require $\Lambda\simeq50$--$120$~GeV, while LHC bounds push such a scale to above 1~TeV. 

\section{Final discussion and conclusions}\label{sec:final-discussion}

In this study we have considered the interesting possibility of identifying classes of New Physics models capable of accounting for sizeable contributions to the cLFV and lepton number violating process of $\mu^- \to e^+$ conversion in matter. Especially in the context of SM extensions accommodating a mechanism of (Majorana) neutrino mass generation, the $\mu^- \to e^+$ conversion is of particular interest, as it inherits from the potential for cLFV and $\Delta L=2$ transitions, which are in general associated with the origin of massive neutrinos. It is also highly complementary to other cLFV transitions, and in particular to the well-studied LNV neutrinoless double beta decays. 

In general, and as extensively advocated in the literature, $\mu^- \to e^+$ transitions exhibit a reduced sensitivity to new short range interactions; here, we thus addressed the possibility of having long-range interactions mediating the cLFV and LNV process, proposing associated topologies (cf. Figure~\ref{fig:contacts}), and exploring the contributions relying on the $\nu_R$-LEFT framework. 
We have argued how the strong constraints from $0\nu2\beta$ decays, together with LHC searches and bounds from pion decays, all preclude sizeable contributions from the relevant operators.  

\begin{figure}[p]
    \centering
\includegraphics[width=0.9\linewidth]{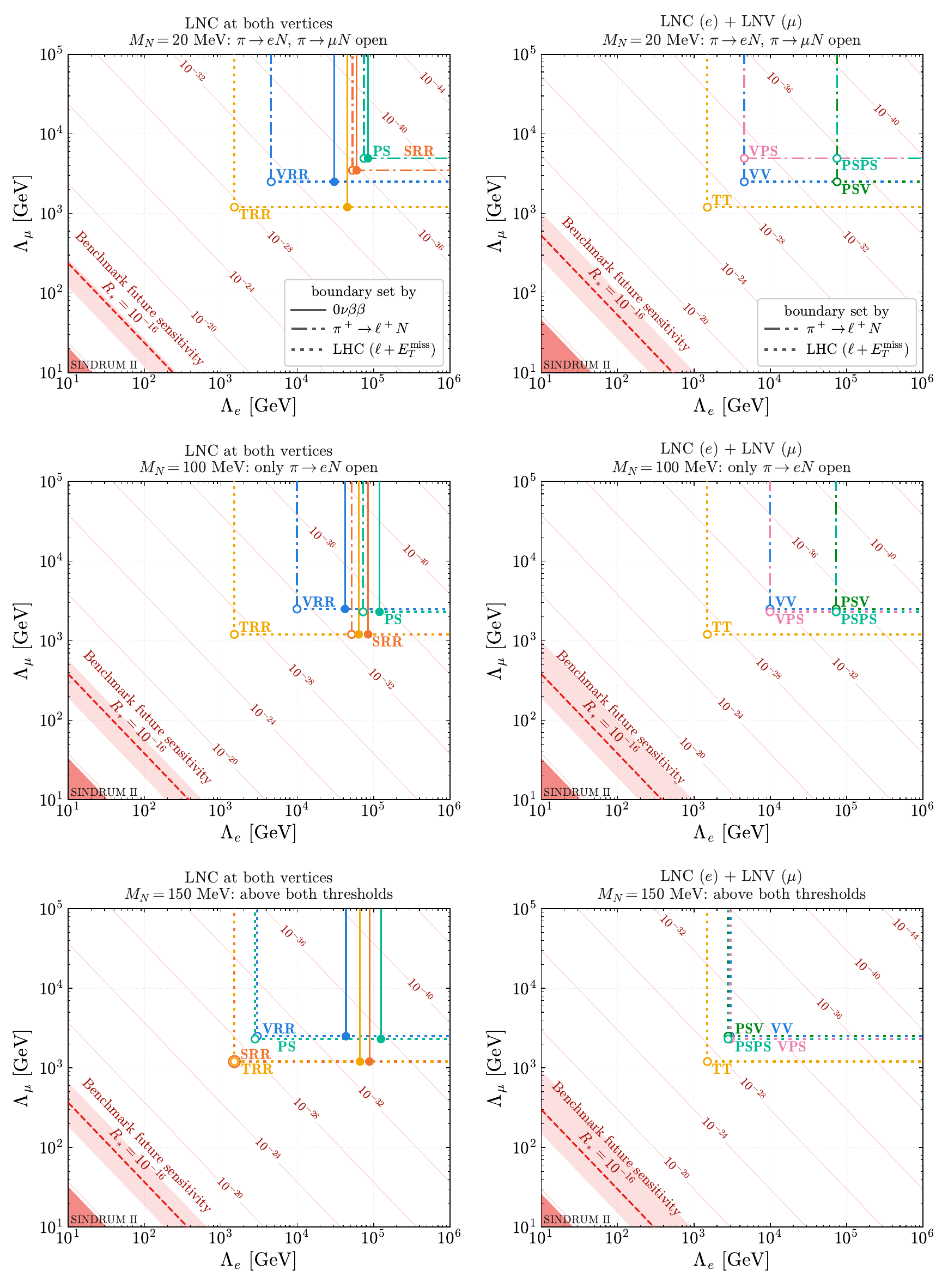}
    \caption{Constraints on the new physics scales associated with the muon and electron contact interactions, $\Lambda_\mu$ vs.  $\Lambda_e$. 
    The different rows correspond to distinct mass regimes for the sterile neutrino mass $M_N$ (from top to bottom, $M_N=20, 100, 150$~MeV). On the left column, LNC contact interactions, while on the right one has a $\Delta L=2$ effective muon interaction (see Figure~\ref{fig:contacts}). On each panel, coloured lines reflect the maximal contribution of distinct operators to 
    $R^{\mu^- e^+}_\text{Ti}$ (see text), and the leading associated constraints (full/empty circles denote 
    cases in which $0\nu\beta\beta$ bounds apply/do not apply). Finally, diagonal lines denote isocurves for $R^{\mu^- e^+}_\text{Ti}$. The red shaded area in the corner is excluded by SINDRUM~II, and the dashed red line corresponds to the benchmark future
    sensitivity $R_* = 10^{-16}$ (with associated uncertainty band).
    }
    \label{fig:Energy_scale_pion_bounds}
\end{figure}
In order to highlight the key findings of our work, we have summarised the most relevant aspects in the series of panels of Figure~\ref{fig:Energy_scale_pion_bounds}. 
The various plots show the prospects for the maximal contributions of several operators to $R^{\mu^- e^+}_\text{Ti}$, in the plane spanned by the
values of the scales $\Lambda_e$ and $\Lambda_\mu$ (associated with the
contact operators at the vertices containing an electron or a muon). The three rows of panels correspond to three different benchmark choices for the sterile
neutrino mass $M_N$, thus illustrating the different constraints at play for different mass regimes:
for $M_N = 20$~MeV both $\pi^+ \to e^+ N$ and $\pi^+ \to \mu^+ N$ are kinematically open; for $M_N = 100$~MeV only $\pi^+ \to e^+ N$ is open; finally for $M_N = 150$~MeV, neither channel is open. In other words, while for the three regimes LHC search bounds apply, constraints from pion decays into $\mu^+$ and $e^+$ can also apply in the first two.

The left column corresponds to the case in which both contact interactions (connected to the electron and muon) conserve lepton number, corresponding to case c) in Figure~\ref{fig:contacts}. Consequently, the lepton-number violation needed for $\mu^- \to e^+$ comes exclusively from the Majorana mass of $N$ (mass insertion). 
The labels associated with the coloured lines, VRR, SRR, PS, and TRR (respectively blue, orange, green and yellow),
denote the Lorentz structure of the two contact interactions (vector, scalar, pseudoscalar and tensor), cf.~Eq.~(\ref{eq:nl-match6}). 

In the right column, the contact interaction connected to the electron conserves lepton number, while that connected to the muon violates it (see case d) of Figure~\ref{fig:contacts}). In this scenario, the $\mu^- \to e^+$ conversion width inherits from the momentum part of the $N$ propagator. The two contact interactions are each labelled V, PS, or T, in association with the Lorentz structure of the electron and muon vertices: one thus has blue lines for VV, light (dark) green for PSPS (PSV), pink for VPS and yellow for TT.

In the individual plots and for each given structure (in different colours, labelled with matching colours), the horizontal (vertical) lines show the lower bounds on $\Lambda_\mu$ ($\Lambda_e$); 
the allowed region thus lies in the upper quadrants thus 
defined. 
The different line types indicate the observable that sets the corresponding bounds. Solid lines correspond to 
$0\nu\beta\beta$ decay bounds, dash-dotted lines for $\pi^+ \to \ell^+ N$ and dotted lines for LHC
searches for $\ell + E_T^{\mathrm{miss}}$.  The circles at the corners of the allowed
regions correspond to the maximal allowed conversion rates: the filled circles correspond to the case when $0\nu\beta\beta$ decay bounds apply, e.g., for a single Majorana $N$; the empty circles correspond to the case when the $0\nu\beta\beta$ decay bounds do not apply, for instance, if the lepton number is violated only at the contact interaction connected to the muon or if $N$ is protected by a symmetry forbidding $0\nu\beta\beta$
(as is the case of a $L_e - L_\mu$ symmetry discussed in Section~\ref{sec:mue}). 
The isolines for $R^{\mu^- e^+}_\text{Ti}$ are shown in red, with each by the corresponding value. 
The shaded red area is already excluded by SINDRUM~II, while the dashed red line corresponds to a future
sensitivity $R_* = 10^{-16}$, and the band shows the associated uncertainty (see Table~\ref{tab:mue-settings}).

\medskip
The various panels in Figure~\ref{fig:Energy_scale_pion_bounds} unambiguously reveal that contributions to $R^{\mu^- e^+}_\text{Ti}$ close to $R_* \sim 10^{-16}$ would require very low values for the $\Lambda_{e,\mu}$ scales: $\Lambda_e \Lambda_\mu$ of around $10^3$~GeV$^2$, or then
having both scales of order $10-100$~GeV. On the other hand, it is clear that LHC bounds alone already force each of these scales to lie above the~TeV range. 
Moreover, and when relevant, bounds from $\pi^+ \to \ell^+ N$ and $0\nu\beta\beta$ decays push these limits to considerably larger values. 

In the case in which $0\nu\beta\beta$ bounds apply, the maximum allowed values of the conversion rate are always constrained to be $R^{\mu^- e^+}_\text{Ti}\lesssim 10^{-32}$,  more than sixteen orders of magnitude below the expected future sensitivity $R_*\sim10^{-16}$; should the underlying theoretical framework allow evading neutrinoless double beta constraints, one can have $R^{\mu^- e^+}_\text{Ti}\lesssim 10^{-25}$, still more than nine orders of magnitude below $R_*$. 

\medskip
Our findings clearly suggest that if a signal of LNV $\mu^- - e^+$ conversion in nuclei is observed in the future, a long-range interaction involving heavy new physics beyond the EW scale cannot possibly account for it. On the other hand, a potential LEFT dimension-9 short-range mechanism would also require a sub-electroweak new physics scale. 
Therefore, any such genuine signal in a future experiment would point towards non-trivial sub-electroweak dynamics.

\vspace*{5mm}

\section*{Acknowledgements}
C.~H. is funded by the Generalitat Valenciana under Plan Gen--T via the CDEIGENT grant No. CIDEIG/2022/16. A.~M-G. is funded via grant No. CIDEXG/2022/20 by the Generalitat Valenciana. This project has received funding from the iMOVE programme of the Spanish National Research Council (CSIC), ref.~IMOVE/25297, which funded A.~M-G.'s research stay at the Laboratoire de Physique de Clermont Auvergne. Part of this work was carried out during that stay. A.~M-G. thanks the laboratory for its hospitality during the stay. C.~H. and A.~M-G.~ also acknowledge support in part from the Spanish grants PID2023-147306NB-I00 and CEX2023-001292-S (MCIU/AEI/10.13039/501100011033). A.~M-G. further acknowledges financial support from the grant “Next Generation EU”/PRTR. This project has received support from the IN2P3 (CNRS) Master Project, ``Hunting for Heavy Neutral Leptons'' (12-PH-0100). 

\bibliographystyle{JHEP}
\bibliography{ref}

@article{Deppisch:2020oyx,
    author = "Deppisch, Frank F. and Fridell, K{\r{a}}re and Harz, Julia",
    title = "{Constraining lepton number violating interactions in rare kaon decays}",
    eprint = "2009.04494",
    archivePrefix = "arXiv",
    primaryClass = "hep-ph",
    reportNumber = "TUM-HEP-1274/20",
    doi = "10.1007/JHEP12(2020)186",
    journal = "JHEP",
    volume = "12",
    pages = "186",
    year = "2020"
}

@article{Endo:2026qof,
    author = "Endo, Motoi and Fridell, K{\r{a}}re and Iwamoto, Sho and Mura, Yushi and Yamamoto, Kei",
    title = "{Feasibility study of lepton number violation in rare B and K meson decays}",
    eprint = "2601.16422",
    archivePrefix = "arXiv",
    primaryClass = "hep-ph",
    reportNumber = "KEK-TH-2791",
    doi = "10.1007/JHEP06(2026)132",
    journal = "JHEP",
    volume = "06",
    pages = "132",
    year = "2026"
}

@article{Fridell:2023rtr,
    author = "Fridell, K{\r{a}}re and Gr{\'a}f, Luk{\'a}{\v{s}} and Harz, Julia and Hati, Chandan",
    title = "{Probing lepton number violation: a comprehensive survey of dimension-7 SMEFT}",
    eprint = "2306.08709",
    archivePrefix = "arXiv",
    primaryClass = "hep-ph",
    reportNumber = "KEK-TH-2486, N3AS-23-014, MITP-23-027, ULB-TH/23-06",
    doi = "10.1007/JHEP05(2024)154",
    journal = "JHEP",
    volume = "05",
    pages = "154",
    year = "2024"
}

@article{deSalas:2020pgw,
    author = "de Salas, P. F. and Forero, D. V. and Gariazzo, S. and Mart\'\i{}nez-Mirav\'e, P. and Mena, O. and Ternes, C. A. and T\'ortola, M. and Valle, J. W. F.",
    title = "{2020 global reassessment of the neutrino oscillation picture}",
    eprint = "2006.11237",
    archivePrefix = "arXiv",
    primaryClass = "hep-ph",
    doi = "10.1007/JHEP02(2021)071",
    journal = "JHEP",
    volume = "02",
    pages = "071",
    year = "2021"
}

@article{Esteban:2024eli,
    author = "Esteban, Ivan and Gonzalez-Garcia, M. C. and Maltoni, Michele and Martinez-Soler, Ivan and Pinheiro, Jo\~ao Paulo and Schwetz, Thomas",
    title = "{NuFit-6.0: updated global analysis of three-flavor neutrino oscillations}",
    eprint = "2410.05380",
    archivePrefix = "arXiv",
    primaryClass = "hep-ph",
    reportNumber = "IFT-UAM/CSIC-24-140, YITP-SB-2024-24, IPPP/24/64",
    doi = "10.1007/JHEP12(2024)216",
    journal = "JHEP",
    volume = "12",
    pages = "216",
    year = "2024"
}

@article{Beccaria:2026uzw,
    author = "Beccaria, M. and Forero, D. V. and Mart\'\i{}nez-Mirav\'e, P. and Ternes, C. A. and T\'ortola, M. and Valle, J. W. F.",
    title = "{Global fit analysis of neutrino oscillations in the JUNO era}",
    eprint = "2612.18488",
    archivePrefix = "arXiv",
    primaryClass = "hep-ph",
    month = "12",
    year = "2026"
}

@article{Weinberg:1979sa,
    author = "Weinberg, Steven",
    title = "{Baryon and Lepton Nonconserving Processes}",
    reportNumber = "HUTP-79-A050",
    doi = "10.1103/PhysRevLett.43.1566",
    journal = "Phys. Rev. Lett.",
    volume = "43",
    pages = "1566--1570",
    year = "1979"
}

@article{Babu:2001ex,
    author = "Babu, K. S. and Leung, Chung Ngoc",
    title = "{Classification of effective neutrino mass operators}",
    eprint = "hep-ph/0106054",
    archivePrefix = "arXiv",
    reportNumber = "OSU-HEP-01-02, UDHEP-02-01",
    doi = "10.1016/S0550-3213(01)00504-1",
    journal = "Nucl. Phys. B",
    volume = "619",
    pages = "667--689",
    year = "2001"
}

@article{deGouvea:2007qla,
    author = "de Gouvea, Andre and Jenkins, James",
    title = "{A Survey of Lepton Number Violation Via Effective Operators}",
    eprint = "0708.1344",
    archivePrefix = "arXiv",
    primaryClass = "hep-ph",
    reportNumber = "NUHEP-TH-07-10",
    doi = "10.1103/PhysRevD.77.013008",
    journal = "Phys. Rev. D",
    volume = "77",
    pages = "013008",
    year = "2008"
}

@article{DeGouvea:2019wnq,
    author = "De Gouv\^ea, Andr\'e and Huang, Wei-Chih and K{\"o}nig, Johannes and Sen, Manibrata",
    title = "{Accessible Lepton-Number-Violating Models and Negligible Neutrino Masses}",
    eprint = "1907.02541",
    archivePrefix = "arXiv",
    primaryClass = "hep-ph",
    reportNumber = "NUHEP-TH/19-07, CP3-Origins-2019-027 DNRF90",
    doi = "10.1103/PhysRevD.100.075033",
    journal = "Phys. Rev. D",
    volume = "100",
    number = "7",
    pages = "075033",
    year = "2019"
}

@article{Esser:2026ehc,
    author = "Esser, Fabian and Gr\'af, Luk\'a\v{s} and Hati, Chandan",
    title = "{Cartography of LNV dim-9 SMEFT: implications for radiative neutrino masses and $0\nu\beta\beta$}",
    eprint = "2602.18395",
    archivePrefix = "arXiv",
    primaryClass = "hep-ph",
    doi = "10.1007/JHEP07(2026)206",
    journal = "JHEP",
    volume = "07",
    pages = "206",
    year = "2026"
}

@article{Agostini:2022zub,
    author = "Agostini, Matteo and Benato, Giovanni and Detwiler, Jason A. and Men\'endez, Javier and Vissani, Francesco",
    title = "{Toward the discovery of matter creation with neutrinoless $\beta\beta$ decay}",
    eprint = "2202.01787",
    archivePrefix = "arXiv",
    primaryClass = "hep-ex",
    doi = "10.1103/RevModPhys.95.025002",
    journal = "Rev. Mod. Phys.",
    volume = "95",
    number = "2",
    pages = "025002",
    year = "2023"
}

@article{Coraggio:2026xoq,
    author = "Coraggio, Luigi and de Vries, Jordy and Hergert, Heiko and Mereghetti, Emanuele and Pastore, Saori",
    title = "{Neutrinoless double beta decay: an Effective Field Theory perspective}",
    eprint = "2612.04528",
    archivePrefix = "arXiv",
    primaryClass = "hep-ph",
    reportNumber = "LA-UR-26-28874",
    month = "12",
    year = "2026"
}

@article{Atre:2005eb,
    author = "Atre, Anupama and Barger, Vernon and Han, Tao",
    title = "{Upper bounds on lepton-number violating processes}",
    eprint = "hep-ph/0502163",
    archivePrefix = "arXiv",
    reportNumber = "MADPH-04-1393, FERMILAB-PUB-04-336-T, ANL-HEP-PR-05-7",
    doi = "10.1103/PhysRevD.71.113014",
    journal = "Phys. Rev. D",
    volume = "71",
    pages = "113014",
    year = "2005"
}

@article{Atre:2009rg,
    author = "Atre, Anupama and Han, Tao and Pascoli, Silvia and Zhang, Bin",
    title = "{The Search for Heavy Majorana Neutrinos}",
    eprint = "0901.3589",
    archivePrefix = "arXiv",
    primaryClass = "hep-ph",
    reportNumber = "FERMILAB-PUB-08-086-T, NSF-KITP-08-54, MADPH-06-1466, DCPT-07-198, IPPP-07-99",
    doi = "10.1088/1126-6708/2009/05/030",
    journal = "JHEP",
    volume = "05",
    pages = "030",
    year = "2009"
}

@article{Abada:2019bac,
    author = "Abada, A. and Hati, C. and Marcano, X. and Teixeira, A. M.",
    title = "{Interference effects in LNV and LFV semileptonic decays: the Majorana hypothesis}",
    eprint = "1904.05367",
    archivePrefix = "arXiv",
    primaryClass = "hep-ph",
    reportNumber = "LPT Orsay-19-17",
    doi = "10.1007/JHEP09(2019)017",
    journal = "JHEP",
    volume = "09",
    pages = "017",
    year = "2019"
}

@article{Liao:2019gex,
    author = "Liao, Yi and Ma, Xiao-Dong and Wang, Hao-Lin",
    title = "{Effective field theory approach to lepton number violating decays $K^\pm\rightarrow \pi^\mp l^{\pm}l^{\pm}$: short-distance contribution}",
    eprint = "1909.06272",
    archivePrefix = "arXiv",
    primaryClass = "hep-ph",
    doi = "10.1007/JHEP01(2020)127",
    journal = "JHEP",
    volume = "01",
    pages = "127",
    year = "2020"
}

@article{Liao:2020roy,
    author = "Liao, Yi and Ma, Xiao-Dong and Wang, Hao-Lin",
    title = "{Effective field theory approach to lepton number violating decays $K^\pm\rightarrow \pi^\mp l^{\pm}_\alpha l^{\pm}_\beta$: long-distance contribution}",
    eprint = "2001.07378",
    archivePrefix = "arXiv",
    primaryClass = "hep-ph",
    doi = "10.1007/JHEP03(2020)120",
    journal = "JHEP",
    volume = "03",
    pages = "120",
    year = "2020"
}

@article{Graf:2026gfx,
    author = "Gr\'af, Luk\'a\v{s} and Hati, Chandan and Mart\'\i{}n-Gal\'an, Ana and Scholer, Oliver",
    title = "{Flavorful Lepton-Number-Violating SMEFT: Loop Mixing, $0\nu\beta\beta$ and Rare Meson Decays}",
    eprint = "2609.28382",
    archivePrefix = "arXiv",
    primaryClass = "hep-ph",
    month = "9",
    year = "2026"
}

@article{NA62:2019eax,
    author = "Cortina Gil, Eduardo and others",
    collaboration = "NA62",
    title = "{Searches for lepton number violating $K^+$ decays}",
    eprint = "1905.07770",
    archivePrefix = "arXiv",
    primaryClass = "hep-ex",
    reportNumber = "CERN-EP-2019-104",
    doi = "10.1016/j.physletb.2019.07.041",
    journal = "Phys. Lett. B",
    volume = "797",
    pages = "134794",
    year = "2019"
}

@article{NA62:2021zxl,
    author = "Cortina Gil, Eduardo and others",
    collaboration = "NA62",
    title = "{Search for Lepton Number and Flavor Violation in $K^+$ and $\pi^0$ Decays}",
    eprint = "2105.06759",
    archivePrefix = "arXiv",
    primaryClass = "hep-ex",
    reportNumber = "CERN-EP-2021-090",
    doi = "10.1103/PhysRevLett.127.131802",
    journal = "Phys. Rev. Lett.",
    volume = "127",
    number = "13",
    pages = "131802",
    year = "2021"
}

@article{Kamal:1979vw,
    author = "Kamal, A. N. and Ng, John N.",
    title = "{Majorana Lepton Mediated $\mu^-$ to $e^+$ Conversion in Nuclei}",
    reportNumber = "SLAC-PUB-2301",
    doi = "10.1103/PhysRevD.20.2269",
    journal = "Phys. Rev. D",
    volume = "20",
    pages = "2269",
    year = "1979"
}

@article{Vergados:1980cy,
    author = "Vergados, J. D.",
    title = "{Study of Lepton Nonconserving ($\mu^-$, $e^+$) Reaction Mediated by Higgs Particles}",
    reportNumber = "IOANNINA-145",
    doi = "10.1103/PhysRevD.23.703",
    journal = "Phys. Rev. D",
    volume = "23",
    pages = "703",
    year = "1981"
}

@article{Vergados:1980fp,
    author = "Vergados, J. D. and Ericson, Magda",
    title = "{Study of the ($\mu^-$, $e^+$) Reaction Mediated by Majorana Neutrinos}",
    reportNumber = "CERN-TH-2982",
    doi = "10.1016/0550-3213(82)90399-6",
    journal = "Nucl. Phys. B",
    volume = "195",
    pages = "262--284",
    year = "1982"
}

@article{Leontaris:1982xz,
    author = "Leontaris, G. K. and Vergados, J. D.",
    title = "{Study of the Lepton Violating ($\mu^-$, $e^+$) Reaction in Modern Gauge Theories}",
    reportNumber = "IOANNINA-159",
    doi = "10.1016/0550-3213(83)90317-6",
    journal = "Nucl. Phys. B",
    volume = "224",
    pages = "137",
    year = "1983"
}

@article{Kuno:1999jp,
    author = "Kuno, Yoshitaka and Okada, Yasuhiro",
    title = "{Muon decay and physics beyond the standard model}",
    eprint = "hep-ph/9909265",
    archivePrefix = "arXiv",
    reportNumber = "KEK-PREPRINT-99-69, KEK-TH-639",
    doi = "10.1103/RevModPhys.73.151",
    journal = "Rev. Mod. Phys.",
    volume = "73",
    pages = "151--202",
    year = "2001"
}

@article{Lee:2021hnx,
    author = "Lee, MyeongJae and MacKenzie, Michael",
    title = "{Muon to Positron Conversion}",
    eprint = "2110.07093",
    archivePrefix = "arXiv",
    primaryClass = "hep-ex",
    reportNumber = "FERMILAB-PUB-21-0882-V",
    doi = "10.3390/universe8040227",
    journal = "Universe",
    volume = "8",
    pages = "227",
    year = "2022"
}

@inproceedings{Mu2e-II:2022blh,
    author = "Byrum, K. and others",
    collaboration = "Mu2e-II",
    title = "{Mu2e-II: Muon to electron conversion with PIP-II}",
    booktitle = "{Snowmass 2021}",
    eprint = "2203.07569",
    archivePrefix = "arXiv",
    primaryClass = "hep-ex",
    reportNumber = "FERMILAB-CONF-22-123",
    month = "3",
    year = "2022"
}

@article{MacKenzie:2020hiu,
    author = "MacKenzie, M. and Murat, P.",
    title = "{Search for $\mu^- \rightarrow e^+$ conversion: what can be learned from the SINDRUM-II positron data on a gold target}",
    eprint = "2009.00214",
    archivePrefix = "arXiv",
    primaryClass = "hep-ex",
    reportNumber = "FERMILAB-PUB-20-457-E",
    month = "9",
    year = "2020"
}

@article{Plestid:2020irv,
    author = "Plestid, Ryan and Hill, Richard J.",
    title = "{High energy spectrum of internal positrons from radiative muon capture on nuclei}",
    eprint = "2010.09509",
    archivePrefix = "arXiv",
    primaryClass = "hep-ph",
    reportNumber = "FERMILAB-PUB-20-525-T",
    doi = "10.1103/PhysRevD.103.033002",
    journal = "Phys. Rev. D",
    volume = "103",
    number = "3",
    pages = "033002",
    year = "2021"
}

@article{Dery:2024lem,
    author = "Dery, Avital and Gori, Stefania and Grossman, Yuval and Ligeti, Zoltan",
    title = "{Majorana phases beyond neutrinoless double beta decay}",
    eprint = "2406.18647",
    archivePrefix = "arXiv",
    primaryClass = "hep-ph",
    doi = "10.1007/JHEP10(2024)100",
    journal = "JHEP",
    volume = "10",
    pages = "100",
    year = "2024"
}

@article{Simkovic:2000ma,
    author = "Simkovic, F. and Domin, P. and Kovalenko, S. V. and Faessler, Amand",
    title = "{The $(\mu^-, e^+)$ conversion in nuclei mediated by light Majorana neutrinos}",
    eprint = "hep-ph/0103029",
    archivePrefix = "arXiv",
    journal = "Part. Nucl. Lett.",
    volume = "104",
    pages = "40--52",
    year = "2001"
}

@article{Divari:2002sq,
    author = "Divari, P. C. and Vergados, J. D. and Kosmas, T. S. and Skouras, L. D.",
    title = "{The Exotic double charge exchange $\mu^- \to e^+$ conversion in nuclei}",
    eprint = "nucl-th/0203066",
    archivePrefix = "arXiv",
    doi = "10.1016/S0375-9474(01)01533-0",
    journal = "Nucl. Phys. A",
    volume = "703",
    pages = "409--431",
    year = "2002"
}

@article{Divari:2006lma,
    author = "Divari, P. C. and Vergados, J. D. and Kosmas, T. S.",
    title = "{Transition matrix elements for the exotic double-charge exchange $\mu^- \to e^+$ conversion in $^{27}$Al}",
    doi = "10.1016/j.nuclphysa.2005.12.003",
    journal = "Nucl. Phys. A",
    volume = "767",
    pages = "259--270",
    year = "2006"
}

@article{Liao:2026ple,
    author = "Liao, Yi and Wang, Hao-Lin",
    title = "{Muon-to-positron conversion from light Majorana neutrino exchange: nuclear responses and pion-pole-improved multipoles}",
    eprint = "2610.39135",
    archivePrefix = "arXiv",
    primaryClass = "hep-ph",
    month = "10",
    year = "2026"
}

@article{Geib:2016daa,
    author = "Geib, Tanja and Merle, Alexander",
    title = "{$\mu^-$--$e^+$ Conversion from Short-Range Operators}",
    eprint = "1612.00452",
    archivePrefix = "arXiv",
    primaryClass = "hep-ph",
    doi = "10.1103/PhysRevD.95.055009",
    journal = "Phys. Rev. D",
    volume = "95",
    number = "5",
    pages = "055009",
    year = "2017"
}

@article{Hirsch:1995ek,
    author = "Hirsch, M. and Klapdor-Kleingrothaus, H. V. and Kovalenko, S. G.",
    title = "{Supersymmetry and neutrinoless double beta decay}",
    eprint = "hep-ph/9502385",
    archivePrefix = "arXiv",
    reportNumber = "MPI-H-V6-1995, MPI-H-V-6-1995",
    doi = "10.1103/PhysRevD.53.1329",
    journal = "Phys. Rev. D",
    volume = "53",
    pages = "1329--1348",
    year = "1996"
}

@article{Pas:2000vn,
    author = "Pas, H. and Hirsch, M. and Klapdor-Kleingrothaus, H. V. and Kovalenko, S. G.",
    title = "{A Superformula for neutrinoless double beta decay. 2. The Short range part}",
    eprint = "hep-ph/0008182",
    archivePrefix = "arXiv",
    doi = "10.1016/S0370-2693(00)01359-9",
    journal = "Phys. Lett. B",
    volume = "498",
    pages = "35--39",
    year = "2001"
}

@article{Prezeau:2003xn,
    author = "Prezeau, Gary and Ramsey-Musolf, M. and Vogel, Petr",
    title = "{Neutrinoless double beta decay and effective field theory}",
    eprint = "hep-ph/0303205",
    archivePrefix = "arXiv",
    doi = "10.1103/PhysRevD.68.034016",
    journal = "Phys. Rev. D",
    volume = "68",
    pages = "034016",
    year = "2003"
}

@article{Bonnet:2012kh,
    author = "Bonnet, Florian and Hirsch, Martin and Ota, Toshihiko and Winter, Walter",
    title = "{Systematic decomposition of the neutrinoless double beta decay operator}",
    eprint = "1212.3045",
    archivePrefix = "arXiv",
    primaryClass = "hep-ph",
    reportNumber = "IFIC-12-079, MPP-2012-134, STUPP-12-212",
    doi = "10.1007/JHEP03(2013)055",
    journal = "JHEP",
    volume = "03",
    pages = "055",
    year = "2013",
    note = "[Erratum: JHEP 04, 090 (2014)]"
}

@article{Gonzalez:2015ady,
    author = "Gonz\'alez, M. and Hirsch, M. and Kovalenko, S. G.",
    title = "{QCD running in neutrinoless double beta decay: Short-range mechanisms}",
    eprint = "1511.03945",
    archivePrefix = "arXiv",
    primaryClass = "hep-ph",
    doi = "10.1103/PhysRevD.93.013017",
    journal = "Phys. Rev. D",
    volume = "93",
    number = "1",
    pages = "013017",
    year = "2016",
    note = "[Erratum: Phys.Rev.D 97, 099907 (2018)]"
}

@article{Graf:2018ozy,
    author = "Graf, Lukas and Deppisch, Frank F. and Iachello, Francesco and Kotila, Jenni",
    title = "{Short-Range Neutrinoless Double Beta Decay Mechanisms}",
    eprint = "1806.06058",
    archivePrefix = "arXiv",
    primaryClass = "hep-ph",
    doi = "10.1103/PhysRevD.98.095023",
    journal = "Phys. Rev. D",
    volume = "98",
    number = "9",
    pages = "095023",
    year = "2018"
}

@article{Deppisch:2020ztt,
    author = "Deppisch, Frank F. and Graf, Lukas and Iachello, Francesco and Kotila, Jenni",
    title = "{Analysis of light neutrino exchange and short-range mechanisms in $0\nu\beta\beta$ decay}",
    eprint = "2009.10119",
    archivePrefix = "arXiv",
    primaryClass = "hep-ph",
    doi = "10.1103/PhysRevD.102.095016",
    journal = "Phys. Rev. D",
    volume = "102",
    number = "9",
    pages = "095016",
    year = "2020"
}

@article{Liao:2026mcf,
    author = "Liao, Yi and Wang, Hao-Lin",
    title = "{Muon-to-positron conversion from local dimension-nine operators: pion-pole-improved nuclear multipoles}",
    eprint = "2609.37727",
    archivePrefix = "arXiv",
    primaryClass = "hep-ph",
    month = "9",
    year = "2026"
}

@article{Helo:2013dla,
    author = "Helo, J. C. and Hirsch, M. and Kovalenko, S. G. and Pas, H.",
    title = "{Neutrinoless double beta decay and lepton number violation at the LHC}",
    eprint = "1303.0899",
    archivePrefix = "arXiv",
    primaryClass = "hep-ph",
    doi = "10.1103/PhysRevD.88.011901",
    journal = "Phys. Rev. D",
    volume = "88",
    number = "1",
    pages = "011901",
    year = "2013"
}

@article{Blennow:2010th,
    author = "Blennow, Mattias and Fernandez-Martinez, Enrique and Lopez-Pavon, Jacobo and Menendez, Javier",
    title = "{Neutrinoless double beta decay in seesaw models}",
    eprint = "1005.3240",
    archivePrefix = "arXiv",
    primaryClass = "hep-ph",
    reportNumber = "MPP-2010-40, IFT-UAM-CSIC-10-26, FTUAM-10-06, EURONU-WP6-10-18",
    doi = "10.1007/JHEP07(2010)096",
    journal = "JHEP",
    volume = "07",
    pages = "096",
    year = "2010"
}

@article{Mitra:2011qr,
    author = "Mitra, Manimala and Senjanovic, Goran and Vissani, Francesco",
    title = "{Neutrinoless Double Beta Decay and Heavy Sterile Neutrinos}",
    eprint = "1108.0004",
    archivePrefix = "arXiv",
    primaryClass = "hep-ph",
    doi = "10.1016/j.nuclphysb.2011.10.035",
    journal = "Nucl. Phys. B",
    volume = "856",
    pages = "26--73",
    year = "2012"
}

@article{Lopez-Pavon:2012yda,
    author = "Lopez-Pavon, J. and Pascoli, S. and Wong, Chan-fai",
    title = "{Can heavy neutrinos dominate neutrinoless double beta decay?}",
    eprint = "1209.5342",
    archivePrefix = "arXiv",
    primaryClass = "hep-ph",
    reportNumber = "IPPP-12-68, DCPT-12-136",
    doi = "10.1103/PhysRevD.87.093007",
    journal = "Phys. Rev. D",
    volume = "87",
    number = "9",
    pages = "093007",
    year = "2013"
}

@article{Bolton:2019pcu,
    author = "Bolton, Patrick D. and Deppisch, Frank F. and Bhupal Dev, P. S.",
    title = "{Neutrinoless double beta decay versus other probes of heavy sterile neutrinos}",
    eprint = "1912.03058",
    archivePrefix = "arXiv",
    primaryClass = "hep-ph",
    doi = "10.1007/JHEP03(2020)170",
    journal = "JHEP",
    volume = "03",
    pages = "170",
    year = "2020"
}

@article{Doi:1985dx,
    author = "Doi, M. and Kotani, T. and Takasugi, E.",
    title = "{Double beta Decay and Majorana Neutrino}",
    reportNumber = "OS-GE-85-03",
    doi = "10.1143/PTPS.83.1",
    journal = "Prog. Theor. Phys. Suppl.",
    volume = "83",
    pages = "1",
    year = "1985"
}

@article{Hirsch:1996ye,
    author = "Hirsch, M. and Klapdor-Kleingrothaus, H. V. and Kovalenko, S. G.",
    title = "{New leptoquark mechanism of neutrinoless double beta decay}",
    eprint = "hep-ph/9603213",
    archivePrefix = "arXiv",
    doi = "10.1103/PhysRevD.54.R4207",
    journal = "Phys. Rev. D",
    volume = "54",
    pages = "R4207--R4210",
    year = "1996"
}

@article{Pas:1999fc,
    author = "Pas, H. and Hirsch, M. and Klapdor-Kleingrothaus, H. V. and Kovalenko, S. G.",
    title = "{Towards a superformula for neutrinoless double beta decay}",
    doi = "10.1016/S0370-2693(99)00330-5",
    journal = "Phys. Lett. B",
    volume = "453",
    pages = "194--198",
    year = "1999"
}

@article{Deppisch:2012nb,
    author = "Deppisch, Frank F. and Hirsch, Martin and Pas, Heinrich",
    title = "{Neutrinoless Double Beta Decay and Physics Beyond the Standard Model}",
    eprint = "1208.0727",
    archivePrefix = "arXiv",
    primaryClass = "hep-ph",
    reportNumber = "IFIC-12-56",
    doi = "10.1088/0954-3899/39/12/124007",
    journal = "J. Phys. G",
    volume = "39",
    pages = "124007",
    year = "2012"
}

@article{Helo:2016vsi,
    author = "Helo, J. C. and Hirsch, M. and Ota, T.",
    title = "{Long-range contributions to double beta decay revisited}",
    eprint = "1602.03362",
    archivePrefix = "arXiv",
    primaryClass = "hep-ph",
    doi = "10.1007/JHEP06(2016)006",
    journal = "JHEP",
    volume = "06",
    pages = "006",
    year = "2016"
}

@article{Arbelaez:2016zlt,
    author = "Arbel\'aez, Carolina and Gonz\'alez, Marcela and Hirsch, Martin and Kovalenko, Sergey",
    title = "{QCD Corrections and Long-Range Mechanisms of neutrinoless double beta decay}",
    eprint = "1610.04096",
    archivePrefix = "arXiv",
    primaryClass = "hep-ph",
    reportNumber = "IFIC-16-70, IFIC/16-70",
    doi = "10.1103/PhysRevD.94.096014",
    journal = "Phys. Rev. D",
    volume = "94",
    number = "9",
    pages = "096014",
    year = "2016",
    note = "[Erratum: Phys.Rev.D 97, 099904 (2018)]"
}

@article{Lehman:2014jma,
    author = "Lehman, Landon",
    title = "{Extending the Standard Model Effective Field Theory with the Complete Set of Dimension-7 Operators}",
    eprint = "1410.4193",
    archivePrefix = "arXiv",
    primaryClass = "hep-ph",
    doi = "10.1103/PhysRevD.90.125023",
    journal = "Phys. Rev. D",
    volume = "90",
    number = "12",
    pages = "125023",
    year = "2014"
}

@article{Liao:2016hru,
    author = "Liao, Yi and Ma, Xiao-Dong",
    title = "{Renormalization Group Evolution of Dimension-seven Baryon- and Lepton-number-violating Operators}",
    eprint = "1607.07309",
    archivePrefix = "arXiv",
    primaryClass = "hep-ph",
    doi = "10.1007/JHEP11(2016)043",
    journal = "JHEP",
    volume = "11",
    pages = "043",
    year = "2016"
}

@article{Graesser:2016bpz,
    author = "Graesser, Michael L.",
    title = "{An electroweak basis for neutrinoless double $\beta$ decay}",
    eprint = "1606.04549",
    archivePrefix = "arXiv",
    primaryClass = "hep-ph",
    reportNumber = "LA-UR-16-23550",
    doi = "10.1007/JHEP08(2017)099",
    journal = "JHEP",
    volume = "08",
    pages = "099",
    year = "2017"
}

@article{Liao:2020jmn,
    author = "Liao, Yi and Ma, Xiao-Dong",
    title = "{An explicit construction of the dimension-9 operator basis in the standard model effective field theory}",
    eprint = "2007.08125",
    archivePrefix = "arXiv",
    primaryClass = "hep-ph",
    doi = "10.1007/JHEP11(2020)152",
    journal = "JHEP",
    volume = "11",
    pages = "152",
    year = "2020"
}

@article{Li:2020xlh,
    author = "Li, Hao-Lin and Ren, Zhe and Xiao, Ming-Lei and Yu, Jiang-Hao and Zheng, Yu-Hui",
    title = "{Complete set of dimension-nine operators in the standard model effective field theory}",
    eprint = "2007.07899",
    archivePrefix = "arXiv",
    primaryClass = "hep-ph",
    doi = "10.1103/PhysRevD.104.015025",
    journal = "Phys. Rev. D",
    volume = "104",
    number = "1",
    pages = "015025",
    year = "2021"
}

@article{Fridell:2024pmw,
    author = "Fridell, K\aa{}re and Gr\'af, Luk\'a\v{s} and Harz, Julia and Hati, Chandan",
    title = "{Radiative neutrino masses from dim-7 SMEFT: a simplified multi-scale approach}",
    eprint = "2412.14268",
    archivePrefix = "arXiv",
    primaryClass = "hep-ph",
    reportNumber = "KEK-TH-2673, MITP-24-090",
    doi = "10.1007/JHEP09(2025)050",
    journal = "JHEP",
    volume = "09",
    pages = "050",
    year = "2025"
}

@article{Graf:2025cfk,
    author = "Gr\'af, Luk\'a\v{s} and Hati, Chandan and Mart\'\i{}n-Gal\'an, Ana and Scholer, Oliver",
    title = "{Importance of loop effects in probing lepton number violation}",
    eprint = "2504.00081",
    archivePrefix = "arXiv",
    primaryClass = "hep-ph",
    doi = "10.1103/j8y1-89p5",
    journal = "Phys. Rev. D",
    volume = "113",
    pages = "035031",
    year = "2026"
}

@article{Liao:2025lxg,
    author = "Liao, Yi and Ma, Xiao-Dong and Wang, Hao-Lin and Zhao, Xiang",
    title = "{RGE solver for the complete dim-7 SMEFT interactions and its application to $0\nu\beta\beta$ decay}",
    eprint = "2505.06499",
    archivePrefix = "arXiv",
    primaryClass = "hep-ph",
    doi = "10.1007/JHEP08(2025)138",
    journal = "JHEP",
    volume = "08",
    pages = "138",
    year = "2025"
}

@article{deVries:2026ujz,
    author = "de Vries, J. and Fajfer, S. and Leal, L. P. S. and Sumensari, O. and Funchal, R. Zukanovich",
    title = "{Neutrinoless Double-Beta Decays from Operator Mixing}",
    eprint = "2608.07657",
    archivePrefix = "arXiv",
    primaryClass = "hep-ph",
    month = "8",
    year = "2026"
}

@article{UrrutiaQuiroga:2026yee,
    author = "Urrutia Quiroga, Sebasti\'an and Cirigliano, Vincenzo and Dekens, Wouter and Fuyuto, Kaori and Mereghetti, Emanuele",
    title = "{Flavorful lepton number violation at the EIC}",
    eprint = "2602.22355",
    archivePrefix = "arXiv",
    primaryClass = "hep-ph",
    reportNumber = "INT-PUB-26-006, KEK-TH-2808",
    doi = "10.1007/JHEP10(2026)066",
    journal = "JHEP",
    volume = "10",
    pages = "066",
    year = "2026"
}

@article{Cepedello:2018zvr,
    author = "Cepedello, Ricardo and Deppisch, Frank F. and Gonz\'alez, Lorena and Hati, Chandan and Hirsch, Martin",
    title = "{Neutrinoless Double-$\beta$ Decay with Nonstandard Majoron Emission}",
    eprint = "1811.00031",
    archivePrefix = "arXiv",
    primaryClass = "hep-ph",
    reportNumber = "IFIC/18-38",
    doi = "10.1103/PhysRevLett.122.181801",
    journal = "Phys. Rev. Lett.",
    volume = "122",
    number = "18",
    pages = "181801",
    year = "2019"
}

@article{Bolton:2026gku,
    author = "Bolton, Patrick D. and Boudjema, Noor-In\`es and Deppisch, Frank F. and Hati, Chandan and Majumdar, Chayan",
    title = "{Displaced Signals from Long-lived Particles in Neutrinoless Double Beta Decay}",
    eprint = "2609.05352",
    archivePrefix = "arXiv",
    primaryClass = "hep-ph",
    month = "9",
    year = "2026"
}

@article{Bryman:2019bjg,
    author = "Bryman, D. A. and Shrock, R.",
    title = "{Constraints on Sterile Neutrinos in the MeV to GeV Mass Range}",
    eprint = "1909.11198",
    archivePrefix = "arXiv",
    primaryClass = "hep-ph",
    reportNumber = "TRIUMF-UBC-Stony Brook preprint (YITP-SB-2019-9)",
    doi = "10.1103/PhysRevD.100.073011",
    journal = "Phys. Rev. D",
    volume = "100",
    pages = "073011",
    year = "2019"
}

@article{Bolton:2021pey,
    author = "Bolton, Patrick D. and Deppisch, Frank F. and Fridell, K\aa{}re and Harz, Julia and Hati, Chandan and Kulkarni, Suchita",
    title = "{Probing active-sterile neutrino transition magnetic moments with photon emission from CE$\nu$NS}",
    eprint = "2110.02233",
    archivePrefix = "arXiv",
    primaryClass = "hep-ph",
    reportNumber = "TUM-HEP-1357/21",
    doi = "10.1103/PhysRevD.106.035036",
    journal = "Phys. Rev. D",
    volume = "106",
    number = "3",
    pages = "035036",
    year = "2022"
}

@article{Cirigliano:2018hja,
    author = "Cirigliano, Vincenzo and Dekens, Wouter and de Vries, Jordy and Graesser, Michael L. and Mereghetti, Emanuele and Pastore, Saori and van Kolck, Ubirajara",
    title = "{New leading contribution to neutrinoless double-beta decay}",
    eprint = "1802.10097",
    archivePrefix = "arXiv",
    primaryClass = "hep-ph",
    doi = "10.1103/PhysRevLett.120.202001",
    journal = "Phys. Rev. Lett.",
    volume = "120",
    number = "20",
    pages = "202001",
    year = "2018"
}

@article{Cirigliano:2020dmx,
    author = "Cirigliano, Vincenzo and Dekens, Wouter and de Vries, Jordy and Hoferichter, Martin and Mereghetti, Emanuele",
    title = "{Toward Complete Leading-Order Predictions for Neutrinoless Double $\beta$ Decay}",
    eprint = "2012.11602",
    archivePrefix = "arXiv",
    primaryClass = "nucl-th",
    doi = "10.1103/PhysRevLett.126.172002",
    journal = "Phys. Rev. Lett.",
    volume = "126",
    number = "17",
    pages = "172002",
    year = "2021"
}

@article{Dekens:2020ttz,
    author = "Dekens, Wouter and de Vries, Jordy and Fuyuto, Kaori and Mereghetti, Emanuele and Zhou, Guanghui",
    title = "{Sterile neutrinos and neutrinoless double beta decay in effective field theory}",
    eprint = "2002.07182",
    archivePrefix = "arXiv",
    primaryClass = "hep-ph",
    reportNumber = "LA-UR-20-21376",
    doi = "10.1007/JHEP06(2020)097",
    journal = "JHEP",
    volume = "06",
    pages = "097",
    year = "2020"
}

@article{delAguila:2008ir,
    author = "del Aguila, F. and Bar-Shalom, S. and Soni, A. and Wudka, J.",
    title = "{Heavy Majorana Neutrinos in the Effective Lagrangian Description: Application to Hadron Colliders}",
    eprint = "0806.0876",
    archivePrefix = "arXiv",
    journal = "Phys. Lett. B",
    volume = "670",
    pages = "399--402",
    year = "2009"
}

@article{Aparici:2009fh,
    author = "Aparici, A. and Kim, K. and Santamaria, A. and Wudka, J.",
    title = "{Right-handed neutrino magnetic moments}",
    eprint = "0904.3244",
    archivePrefix = "arXiv",
    doi = "10.1103/PhysRevD.80.013010",
    journal = "Phys. Rev. D",
    volume = "80",
    pages = "013010",
    year = "2009"
}

@article{Bhattacharya:2015vja,
    author = "Bhattacharya, S. and Wudka, J.",
    title = "{Dimension-seven operators in the standard model with right handed neutrinos}",
    eprint = "1505.05264",
    archivePrefix = "arXiv",
    doi = "10.1103/PhysRevD.94.055022",
    journal = "Phys. Rev. D",
    volume = "94",
    pages = "055022",
    year = "2016",
    note = "[Erratum: Phys. Rev. D 95, 039904 (2017)]"
}

@article{Liao:2016qyd,
    author = "Liao, Y. and Ma, X.-D.",
    title = "{Operators up to Dimension Seven in Standard Model Effective Field Theory Extended with Sterile Neutrinos}",
    eprint = "1612.04527",
    archivePrefix = "arXiv",
    doi = "10.1103/PhysRevD.96.015012",
    journal = "Phys. Rev. D",
    volume = "96",
    pages = "015012",
    year = "2017"
}

@article{Jenkins:2017jig,
    author = "Jenkins, E. E. and Manohar, A. V. and Stoffer, P.",
    title = "{Low-Energy Effective Field Theory below the Electroweak Scale: Operators and Matching}",
    eprint = "1709.04486",
    archivePrefix = "arXiv",
    doi = "10.1007/JHEP03(2018)016",
    journal = "JHEP",
    volume = "03",
    pages = "016",
    year = "2018",
    note = "[Erratum: JHEP 12, 043 (2023)]"
}

@article{Minkowski:1977sc,
    author = "Minkowski, P.",
    title = "{$\mu \to e \gamma$ at a Rate of One Out of $10^{9}$ Muon Decays?}",
    doi = "10.1016/0370-2693(77)90435-X",
    journal = "Phys. Lett. B",
    volume = "67",
    pages = "421--428",
    year = "1977"
}

@inproceedings{Yanagida:1979as,
    author = "Yanagida, T.",
    editor = "Sawada, O. and Sugamoto, A.",
    title = "{Horizontal gauge symmetry and masses of neutrinos}",
    booktitle = "{Proceedings of the Workshop on the Unified Theory and the Baryon Number in the Universe}",
    publisher = "KEK",
    address = "Tsukuba, Japan",
    journal = "Conf. Proc. C",
    volume = "7902131",
    pages = "95--99",
    year = "1979"
}

@inproceedings{Gell-Mann:1979vob,
    author = "Gell-Mann, M. and Ramond, P. and Slansky, R.",
    editor = "van Nieuwenhuizen, P. and Freedman, D. Z.",
    title = "{Complex Spinors and Unified Theories}",
    booktitle = "{Supergravity}",
    publisher = "North-Holland",
    address = "Amsterdam",
    journal = "Conf. Proc. C",
    volume = "790927",
    pages = "315--321",
    eprint = "1306.4669",
    archivePrefix = "arXiv",
    year = "1979"
}

@article{Mohapatra:1979ia,
    author = "Mohapatra, R. N. and Senjanovi{\'c}, G.",
    title = "{Neutrino Mass and Spontaneous Parity Nonconservation}",
    doi = "10.1103/PhysRevLett.44.912",
    journal = "Phys. Rev. Lett.",
    volume = "44",
    pages = "912",
    year = "1980"
}

@article{Schechter:1980gr,
    author = "Schechter, J. and Valle, J. W. F.",
    title = "{Neutrino Masses in SU(2) $\times$ U(1) Theories}",
    doi = "10.1103/PhysRevD.22.2227",
    journal = "Phys. Rev. D",
    volume = "22",
    pages = "2227",
    year = "1980"
}

@article{Berryman:2016slh,
    author = "Berryman, J. M. and de Gouv{\^e}a, A. and Kelly, K. J. and Kobach, A.",
    title = "{Lepton-Number-Violating Searches for Muon to Positron Conversion}",
    eprint = "1611.00032",
    archivePrefix = "arXiv",
    doi = "10.1103/PhysRevD.95.115010",
    journal = "Phys. Rev. D",
    volume = "95",
    pages = "115010",
    year = "2017"
}

@article{Geib:2016atx,
    author = "Geib, T. and Merle, A.",
    title = "{$\mu^-$-$e^+$ Conversion from Short-Range Operators}",
    eprint = "1612.00452",
    archivePrefix = "arXiv",
    doi = "10.1103/PhysRevD.95.055009",
    journal = "Phys. Rev. D",
    volume = "95",
    pages = "055009",
    year = "2017"
}

@article{He:1990pn,
    author = "He, X.-G. and Joshi, G. C. and Lew, H. and Volkas, R. R.",
    title = "{New $Z'$ phenomenology}",
    doi = "10.1103/PhysRevD.43.R22",
    journal = "Phys. Rev. D",
    volume = "43",
    pages = "R22",
    year = "1991"
}

@article{Cirigliano:2017djv,
    author = "Cirigliano, V. and Dekens, W. and de Vries, J. and Graesser, M. L. and Mereghetti, E.",
    title = "{Neutrinoless double beta decay in chiral effective field theory: lepton number violation at dimension seven}",
    eprint = "1708.09390",
    archivePrefix = "arXiv",
    doi = "10.1007/JHEP12(2017)082",
    journal = "JHEP",
    volume = "12",
    pages = "082",
    year = "2017"
}

@article{Jenkins:2017dyc,
    author = "Jenkins, E. E. and Manohar, A. V. and Stoffer, P.",
    title = "{Low-Energy Effective Field Theory below the Electroweak Scale: Anomalous Dimensions}",
    eprint = "1711.05270",
    archivePrefix = "arXiv",
    doi = "10.1007/JHEP01(2018)084",
    journal = "JHEP",
    volume = "01",
    pages = "084",
    year = "2018",
    note = "[Erratum: JHEP 12, 042 (2023)]"
}

@article{KamLAND-Zen:2024eml,
    author = "Abe, S. and others",
    collaboration = "KamLAND-Zen",
    title = "{Search for Majorana Neutrinos with the Complete KamLAND-Zen Dataset}",
    eprint = "2406.11438",
    archivePrefix = "arXiv",
    doi = "10.1103/jkf6-48j8",
    year = "2024"
}

@article{LEGEND:2025jwu,
    author = "{LEGEND Collaboration}",
    title = "{First Results on the Search for Lepton Number Violating Neutrinoless Double Beta Decay with the LEGEND-200 Experiment}",
    eprint = "2505.10440",
    archivePrefix = "arXiv",
    year = "2025"
}

@article{Cirigliano:2017tvr,
    author = "Cirigliano, V. and Dekens, W. and Mereghetti, E. and Walker-Loud, A.",
    title = "{Neutrinoless double beta decay in effective field theory: the light Majorana neutrino exchange mechanism}",
    eprint = "1710.01729",
    archivePrefix = "arXiv",
    doi = "10.1103/PhysRevC.97.065501",
    journal = "Phys. Rev. C",
    volume = "97",
    pages = "065501",
    year = "2018",
    note = "[Erratum: Phys. Rev. C 100, 019903 (2019)]"
}

@article{Cirigliano:2018yza,
    author = "Cirigliano, V. and Dekens, W. and de Vries, J. and Graesser, M. L. and Mereghetti, E.",
    title = "{A neutrinoless double beta decay master formula from effective field theory}",
    eprint = "1806.02780",
    archivePrefix = "arXiv",
    doi = "10.1007/JHEP12(2018)097",
    journal = "JHEP",
    volume = "12",
    pages = "097",
    year = "2018"
}

@article{deVries:2022nyh,
    author = "de Vries, J. and Li, G. and Ramsey-Musolf, M. J. and Vasquez, J. C.",
    title = "{Light sterile neutrinos, left-right symmetry, and $0\nu\beta\beta$ decay}",
    eprint = "2209.03031",
    archivePrefix = "arXiv",
    doi = "10.1007/JHEP11(2022)056",
    journal = "JHEP",
    volume = "11",
    pages = "056",
    year = "2022"
}

@article{Faessler:2014kka,
    author = "Faessler, A. and Gonz{\'a}lez, M. and Kovalenko, S. and {\v{S}}imkovic, F.",
    title = "{Arbitrary mass Majorana neutrinos in neutrinoless double beta decay}",
    eprint = "1408.6077",
    archivePrefix = "arXiv",
    doi = "10.1103/PhysRevD.90.096010",
    journal = "Phys. Rev. D",
    volume = "90",
    pages = "096010",
    year = "2014"
}

@article{Hyvarinen:2015bda,
    author = "Hyv{\"a}rinen, J. and Suhonen, J.",
    title = "{Nuclear matrix elements for $0\nu\beta\beta$ decays with light or heavy Majorana-neutrino exchange}",
    doi = "10.1103/PhysRevC.91.024613",
    journal = "Phys. Rev. C",
    volume = "91",
    pages = "024613",
    year = "2015"
}

@article{Menendez:2017fdf,
    author = "Men{\'e}ndez, J.",
    title = "{Neutrinoless $\beta\beta$ decay mediated by the exchange of light and heavy neutrinos: The role of nuclear structure correlations}",
    eprint = "1804.02105",
    archivePrefix = "arXiv",
    journal = "J. Phys. G",
    volume = "45",
    pages = "014003",
    year = "2018"
}

@article{Scholer:2023bnn,
    author = "Scholer, O. and de Vries, J. and Gr{\'a}f, L.",
    title = "{$\nu$DoBe --- A Python tool for neutrinoless double beta decay}",
    eprint = "2304.05415",
    archivePrefix = "arXiv",
    doi = "10.1007/JHEP08(2023)043",
    journal = "JHEP",
    volume = "08",
    pages = "043",
    year = "2023"
}

@article{SINDRUMII:1998mwd,
    author = "Kaulard, J. and others",
    collaboration = "SINDRUM II",
    title = "{Improved limit on the branching ratio of $\mu^- \to e^+$ conversion on titanium}",
    journal = "Phys. Lett. B",
    volume = "422",
    pages = "334",
    year = "1998"
}

@article{Yeo:2017fej,
    author = "Yeo, B. and Kuno, Y. and Lee, M. and Zuber, K.",
    title = "{Future experimental improvement for the search of lepton-number-violating processes in the $e\mu$ sector}",
    eprint = "1705.07464",
    archivePrefix = "arXiv",
    doi = "10.1103/PhysRevD.96.075027",
    journal = "Phys. Rev. D",
    volume = "96",
    pages = "075027",
    year = "2017"
}

@article{Domin:2004tk,
    author = "Domin, P. and Kovalenko, S. and Faessler, A. and {\v{S}}imkovic, F.",
    title = "{Nuclear $\mu^- \to e^+$ conversion mediated by Majorana neutrinos}",
    eprint = "nucl-th/0409033",
    archivePrefix = "arXiv",
    doi = "10.1103/PhysRevC.70.065501",
    journal = "Phys. Rev. C",
    volume = "70",
    pages = "065501",
    year = "2004"
}

@article{Engel:2016xgb,
    author = "Engel, J. and Men{\'e}ndez, J.",
    title = "{Status and Future of Nuclear Matrix Elements for Neutrinoless Double-Beta Decay: A Review}",
    eprint = "1610.06548",
    archivePrefix = "arXiv",
    doi = "10.1088/1361-6633/aa5bc5",
    journal = "Rept. Prog. Phys.",
    volume = "80",
    pages = "046301",
    year = "2017"
}

@article{Yao:2019rck,
    author = "Yao, J. M. and Bally, B. and Engel, J. and Wirth, R. and Rodr{\'\i}guez, T. R. and Hergert, H.",
    title = "{$Ab Initio$ Treatment of Collective Correlations and the Neutrinoless Double Beta Decay of $^{48}$Ca}",
    eprint = "1908.05424",
    archivePrefix = "arXiv",
    primaryClass = "nucl-th",
    doi = "10.1103/PhysRevLett.124.232501",
    journal = "Phys. Rev. Lett.",
    volume = "124",
    number = "23",
    pages = "232501",
    year = "2020"
}

@article{Belley:2020ejd,
    author = "Belley, A. and Payne, C. G. and Stroberg, S. R. and Miyagi, T. and Holt, J. D.",
    title = "{$Ab Initio$ Neutrinoless Double-Beta Decay Matrix Elements for $^{48}$Ca , $^{76}$Ge , and $^{82}$Se}",
    eprint = "2008.06588",
    archivePrefix = "arXiv",
    primaryClass = "nucl-th",
    doi = "10.1103/PhysRevLett.126.042502",
    journal = "Phys. Rev. Lett.",
    volume = "126",
    number = "4",
    pages = "042502",
    year = "2021"
}

@article{Novario:2020dmr,
    author = "Novario, S. and Gysbers, P. and Engel, J. and Hagen, G. and Jansen, G. R. and Morris, T. D. and Navr{\'a}til, P. and Papenbrock, T. and Quaglioni, S.",
    title = "{Coupled-Cluster Calculations of Neutrinoless Double-$\beta$ Decay in $^{48}$Ca}",
    eprint = "2008.09696",
    archivePrefix = "arXiv",
    primaryClass = "nucl-th",
    doi = "10.1103/PhysRevLett.126.182502",
    journal = "Phys. Rev. Lett.",
    volume = "126",
    number = "18",
    pages = "182502",
    year = "2021"
}

@article{Wirth:2021pij,
    author = "Wirth, R. and Yao, J. M. and Hergert, H.",
    title = "{Ab~Initio Calculation of the Contact Operator Contribution in the Standard Mechanism for Neutrinoless Double Beta Decay}",
    eprint = "2105.05415",
    archivePrefix = "arXiv",
    primaryClass = "nucl-th",
    doi = "10.1103/PhysRevLett.127.242502",
    journal = "Phys. Rev. Lett.",
    volume = "127",
    number = "24",
    pages = "242502",
    year = "2021"
}

@article{Alcaide:2019pnf,
    author = "Alcaide, Julien and Banerjee, Shankha and Chala, Mikael and Titov, Arsenii",
    title = "{Probes of the Standard Model effective field theory extended with a right-handed neutrino}",
    eprint = "1905.11375",
    archivePrefix = "arXiv",
    primaryClass = "hep-ph",
    reportNumber = "IPPP/19/43, FTUV-19-0524, IFIC/19-28",
    doi = "10.1007/JHEP08(2019)031",
    journal = "JHEP",
    volume = "08",
    pages = "031",
    year = "2019"
}

@article{PIENU:2017wbj,
    author = "Aguilar-Arevalo, A. and others",
    collaboration = "PIENU",
    title = "{Improved search for heavy neutrinos in the decay $\pi\rightarrow e\nu$}",
    eprint = "1712.03275",
    archivePrefix = "arXiv",
    primaryClass = "hep-ex",
    doi = "10.1103/PhysRevD.97.072012",
    journal = "Phys. Rev. D",
    volume = "97",
    number = "7",
    pages = "072012",
    year = "2018"
}

@article{Britton:1992xv,
    author = "Britton, D. I. and others",
    title = "{Improved search for massive neutrinos in pi+ ---{\ensuremath{>}} e+ neutrino decay}",
    reportNumber = "TRI-PP-92-29",
    doi = "10.1103/PhysRevD.46.R885",
    journal = "Phys. Rev. D",
    volume = "46",
    pages = "R885--R887",
    year = "1992"
}

@article{ATLAS:2017jbq,
    author = "Aaboud, Morad and others",
    collaboration = "ATLAS",
    title = "{Search for a new heavy gauge boson resonance decaying into a lepton and missing transverse momentum in 36 fb$^{-1}$ of $pp$ collisions at $\sqrt{s} =$ 13 TeV with the ATLAS experiment}",
    eprint = "1706.04786",
    archivePrefix = "arXiv",
    primaryClass = "hep-ex",
    reportNumber = "CERN-EP-2017-082",
    doi = "10.1140/epjc/s10052-018-5877-y",
    journal = "Eur. Phys. J. C",
    volume = "78",
    number = "5",
    pages = "401",
    year = "2018"
}

@article{Li:2020lba,
    author = "Li, Tong and Ma, Xiao-Dong and Schmidt, Michael A.",
    title = "{General neutrino interactions with sterile neutrinos in light of coherent neutrino-nucleus scattering and meson invisible decays}",
    eprint = "2005.01543",
    archivePrefix = "arXiv",
    primaryClass = "hep-ph",
    doi = "10.1007/JHEP07(2020)152",
    journal = "JHEP",
    volume = "07",
    pages = "152",
    year = "2020"
}

@article{Blennow:2023mqx,
    author = "Blennow, Mattias and Fern{\'a}ndez-Mart{\'\i}nez, Enrique and Hern{\'a}ndez-Garc{\'\i}a, Josu and L{\'o}pez-Pav{\'o}n, Jacobo and Marcano, Xabier and Naredo-Tuero, Daniel",
    title = "{Bounds on lepton non-unitarity and heavy neutrino mixing}",
    eprint = "2306.01040",
    archivePrefix = "arXiv",
    primaryClass = "hep-ph",
    reportNumber = "IFT-UAM/CSIC-23-60, FTUV-23-0531.7594, IFIC/23-19",
    doi = "10.1007/JHEP08(2023)030",
    journal = "JHEP",
    volume = "08",
    pages = "030",
    year = "2023"
}

@article{PiENu:2015seu,
    author = "Aguilar-Arevalo, A. and others",
    collaboration = "PiENu",
    title = "{Improved Measurement of the $\pi \to \textrm{e} \nu$ Branching Ratio}",
    eprint = "1506.05845",
    archivePrefix = "arXiv",
    primaryClass = "hep-ex",
    doi = "10.1103/PhysRevLett.115.071801",
    journal = "Phys. Rev. Lett.",
    volume = "115",
    number = "7",
    pages = "071801",
    year = "2015"
}

@article{Abada:2017jjx,
    author = "Abada, Asmaa and De Romeri, Valentina and Lucente, Michele and Teixeira, Ana M. and Toma, Takashi",
    title = "{Effective Majorana mass matrix from tau and pseudoscalar meson lepton number violating decays}",
    eprint = "1712.03984",
    archivePrefix = "arXiv",
    primaryClass = "hep-ph",
    reportNumber = "LPT-Orsay-17-76, TUM-HEP-1115-17, CP3-17-52",
    doi = "10.1007/JHEP02(2018)169",
    journal = "JHEP",
    volume = "02",
    pages = "169",
    year = "2018"
}

@article{COMET:2018auw,
    author = "Abramishvili, R. and others",
    collaboration = "COMET",
    title = "{COMET Phase-I Technical Design Report}",
    eprint = "1812.09018",
    archivePrefix = "arXiv",
    primaryClass = "physics.ins-det",
    doi = "10.1093/ptep/ptz125",
    journal = "PTEP",
    volume = "2020",
    number = "3",
    pages = "033C01",
    year = "2020"
}

@article{Moritsu:2022lem,
    author = "Moritsu, Manabu",
    collaboration = "COMET",
    title = "{Search for Muon-to-Electron Conversion with the COMET Experiment {\textdagger}}",
    eprint = "2203.06365",
    archivePrefix = "arXiv",
    primaryClass = "hep-ex",
    doi = "10.3390/universe8040196",
    journal = "Universe",
    volume = "8",
    number = "4",
    pages = "196",
    year = "2022"
}

@article{Mu2e:2014fns,
    author = "Bartoszek, L. and others",
    collaboration = "Mu2e",
    title = "{Mu2e Technical Design Report}",
    eprint = "1501.05241",
    archivePrefix = "arXiv",
    primaryClass = "physics.ins-det",
    reportNumber = "FERMILAB-TM-2594, FERMILAB-DESIGN-2014-01",
    doi = "10.2172/1172555",
    month = "10",
    year = "2014"
}
\end{document}